\documentclass[aps,prd,reprint,superscriptaddress,nofootinbib]{revtex4-2}

\usepackage{amsmath,amssymb}
\usepackage{graphicx}
\usepackage{bm}
\usepackage{hyperref}
\usepackage{slashed}
\usepackage{float}
\usepackage{booktabs} 
\usepackage{orcidlink}
\usepackage{float}

\begin{document}

\title{Nucleon, Roper and $N(1535)$ resonances in vacuum and a dense medium}

\author{M.~Shekari Tousi\,\orcidlink{0009-0007-7195-0838}}
\email{marzie.sh.tousi@ut.ac.ir}
\affiliation{Department of Physics, University of Tehran, North Karegar Avenue, Tehran 14395-547, Iran}

\author{N.~Er\,\orcidlink{0000-0002-8290-434X}}
\email{nuray@ibu.edu.tr}
\affiliation{Department of Physics, Bolu Abant \.{I}zzet Baysal University, G\"{o}lk\"{o}y Campus, 14030 Bolu, T\"{u}rkiye}

\author{K.~Azizi\,\orcidlink{0000-0003-3741-2167}}
\email[Corresponding author: ]{kazem.azizi@ut.ac.ir}
\affiliation{Department of Physics, University of Tehran, North Karegar Avenue, Tehran 14395-547, Iran}
\affiliation{Department of Physics, Faculty of Engineering and Natural Sciences, Dogus University, Dudullu-\"{U}mraniye, 34775 Istanbul, T\"{u}rkiye}

\date{\today}

\begin{abstract}
We investigate the masses and residues of the nucleon ground state $N(939)$,
the Roper resonance $N(1440)$, interpreted as its first radial excitation, and
the negative-parity resonance $N(1535)$, interpreted as its first orbital
excitation, in vacuum and in cold, isospin-symmetric nuclear matter using QCD
sum rules with the general nucleon interpolating current. Both parities are
included in the hadronic representation, and the in-medium quark, gluon and
mixed condensates, as well as the vector self-energy, are taken into account.
The three states are extracted successively with state-dependent continuum
thresholds, and the working windows of the Borel parameter, the continuum
thresholds and the mixing parameter of the current are fixed from the standard
criteria of the method. At the Ioffe point of the mixing parameter ($\beta=-1$), the vacuum masses of $N(939)$,
$N(1440)$ and $N(1535)$ agree with the experimental values to within about
$7\%$, $2\%$ and $1\%$, respectively. At nuclear saturation density the masses
are reduced by about $22\%$, $18\%$ and $17\%$, and the residues by
about $13\%$, $4\%$ and $3\%$, so that the relative reduction is somewhat smaller for the Roper resonance and $N(1535)$ than for the ground state, although this difference lies within the uncertainties. We also provide simple parametrizations of
the density dependence of these quantities. The mass splitting between
$N(1535)$ and $N(939)$ decreases only slightly, from about $0.51$ to
$0.47~\mathrm{GeV}$, a change that lies within the uncertainties and is
therefore compatible with, but does not establish, a partial restoration of
chiral symmetry.
\end{abstract}

\maketitle


\section{Introduction}
\label{sec:intro}

Understanding how the properties of hadrons and nuclei emerge from quantum chromodynamics (QCD) in the nonperturbative regime is one of the central goals of hadron and nuclear physics. The nucleon, as the lightest baryon and the building block of ordinary matter, occupies a special place in this program: the bulk of its mass is generated by nonperturbative QCD dynamics---including dynamical chiral symmetry breaking and confinement---rather than by the small current-quark masses. In a dense medium, the properties of the nucleon and its excitations are expected to be sensitive to the partial restoration of chiral symmetry and to the structure of nuclear matter; see Ref.~\cite{Hayano:2010} for a review of hadron properties in the nuclear medium. Such properties may therefore be relevant to the interpretation of experimental programs that explore baryon-rich matter, such as HADES at GSI~\cite{Kornakov:2018xxx,HADES:2019mac}, NA61/SHINE at the CERN SPS~\cite{NA61SHINE:2020iqu}, CBM at FAIR~\cite{CBM:2016kpk}, and MPD at NICA~\cite{MPD:2022qhn}. Reliable theoretical information on how the mass and the residue (the coupling strength of a state to the interpolating current) of the nucleon and its excitations change from vacuum to nuclear matter is thus of considerable interest.

Among nonperturbative approaches, QCD sum rules, introduced by Shifman, Vainshtein, and Zakharov~\cite{Shifman:1978bx,Shifman:1978by}, provide an analytic framework that relates hadronic parameters to QCD parameters and vacuum condensates. The method was extended to baryons by Ioffe~\cite{Ioffe:1981kw,Ioffe:1983ju}, whose analysis connected the nucleon mass to the quark condensate, and has since been developed in several directions, including radiative corrections, the choice of interpolating currents, and the modeling of the continuum; for a recent review of baryons in QCD sum rules, see Ref.~\cite{Zhang:2025baryons}, while the role of the QCD vacuum in hadron properties is discussed in Ref.~\cite{Shifman:1998snapshots}. The extraction of masses and residues is, however, not free of ambiguities. In the nucleon channel, the results depend on the mixing parameter of the general interpolating current~\cite{Leinweber:1994nm,Ohtani:2012parity}, the chirally even and odd structures differ in their Borel-window behavior~\cite{Jido:1996,Leinweber:1994nm}, and the outcome is sensitive to the continuum model. These issues remain under active study. Alternatives to the standard Borel sum rules include finite-energy sum rules~\cite{Nasrallah:2013,Nasrallah:2023} and parity-projected sum rules analyzed with the maximum entropy method~\cite{Ohtani:2012parity}. In a recent comparison in the nucleon channel, Euclidean-time sum rules were contrasted with the standard Borel sum rules, and Gaussian sum rules were found to have roughly the same status as the Borel ones~\cite{Smilga:2026}.

The extension of QCD sum rules to finite baryon density treats the nucleon as a quasiparticle propagating in nuclear matter, with Lorentz-scalar and vector self-energies expressed through in-medium condensates; see Ref.~\cite{Cohen:1995review} for a review. These studies found large, nearly canceling scalar and vector self-energies, with magnitudes comparable to those of relativistic nuclear phenomenology, although the results are sensitive to the poorly known density dependence of certain four-quark condensates~\cite{Cohen:1995review,Furnstahl:1996new}. To avoid this sensitivity, sum rules built from a mixed correlator of spin-$1/2$ and spin-$3/2$ interpolating fields, which are insensitive to these condensates, were subsequently proposed~\cite{Furnstahl:1996new}. A systematic program by Drukarev, Ryskin, and Sadovnikova addressed symmetric and asymmetric nuclear matter, the self-consistency between condensates and nucleon parameters, radiative corrections, and nuclear-matter equilibrium within the sum-rule framework~\cite{Drukarev:2001,Drukarev:2004,Drukarev:2009,Drukarev:2018}. In vacuum, radiative corrections of order $\alpha_s$ were found to affect mainly the nucleon residue~\cite{Sadovnikova:2005}, whereas at saturation density they increase the vector and scalar self-energies by about $40$ and $30~\mathrm{MeV}$, respectively~\cite{Drukarev:2009}. Mallik and Sarkar, using a phenomenological nucleon self-energy as input, found that the nucleon residue decreases with increasing density~\cite{Mallik:2009}.

Using the most general interpolating current with an arbitrary mixing parameter, Ref.~\cite{Azizi:2014} evaluated the in-medium nucleon mass and residue and reported reductions of about $32\%$ and $15\%$, respectively, relative to their vacuum values. At finite temperature and vanishing baryon density, thermal sum rules that include the additional operators present at $T\neq0$ indicate that the nucleon mass and residue remain nearly unchanged up to $T\simeq0.15~\mathrm{GeV}$ and decrease at higher temperatures, approaching the critical temperature~\cite{Azizi:2015thermal}. Earlier finite-temperature studies, based on chiral perturbation theory~\cite{Leutwyler:1990} and on sum rules~\cite{Adami:1992,Mallik:2001}, addressed the low-temperature shifts of the nucleon pole, the sensitivity of the mass to the thermal behavior of the quark condensate, and the construction of the spectral side of the sum rules in a thermal medium. The same framework has recently been applied to kaons over the temperature-density plane~\cite{Azizi:2026kaons}.

Most of the above works concentrate on the ground-state nucleon, whereas much less is known about the behavior of excited nucleons in vacuum and, in particular, in nuclear matter, even though these states play an important role in the baryon spectrum, in the continuum structure entering the sum rules, and in chiral-symmetry considerations. In the nonrelativistic quark model, the lowest states with $J^P = 1/2^\pm$ are assigned as the $1S$ ground state $N(939)$, the $1P$ negative-parity state $N(1535)$, and the $2S$ radial excitation, commonly identified with the Roper resonance $N(1440)$. The internal structure of these states, however, remains unsettled.

For the Roper resonance, the fact that it lies below $N(1535)$ is at odds with the simplest quark-model ordering, and the proposed interpretations range from a radial excitation to a dynamically generated resonance or a multiquark or hybrid configuration; see Refs.~\cite{Burkert:2019,Burkert:2025} for reviews. Electroproduction data and dressed-quark studies favor a quark core, interpreted as a radial excitation of the nucleon, surrounded by a sizable meson cloud~\cite{Burkert:2019}. Lattice QCD calculations with three-quark interpolating fields have isolated a first positive-parity excitation whose wave function exhibits the single node expected for a $2S$ state~\cite{Roberts:2013,Mahbub:2012}. On the other hand, lattice studies of the nucleon spectrum place the first radial excitation at about $2~\mathrm{GeV}$, well above the physical Roper mass, and analyses based on Hamiltonian effective field theory constrained by lattice results argue against a low-lying quark-model-like state at the Roper energy, suggesting that the physical resonance emerges largely from coupled meson-baryon dynamics~\cite{Liu:2016,Owa:2025}. Diquark-based descriptions, in which the Roper resonance is modeled as a pentaquark-like $[ud]^2\bar{d}$ configuration, have also been explored within QCD sum rules, with a resulting mass compatible with this assignment~\cite{Matheus:2003}. These competing pictures motivate extracting the properties of the $1S$, $1P$, and $2S$ states directly from QCD correlation functions.

For the negative-parity channel, QCD sum rules offer a natural framework because the same nucleon interpolating current couples to both parities. Jido, Kodama, and Oka proposed a method to separate the negative-parity contribution from the positive-parity one, predicted the mass of the lowest negative-parity nucleon, and showed that the parity splitting is governed by the chiral-symmetry-breaking quark condensate; they also found that a suitable choice of the mixing parameter enhances the coupling of the current to the negative-parity state~\cite{Jido:1996,Oka:1997}. This connects the nucleon and $N(1535)$ to the chiral-partner (parity-doublet) picture~\cite{Jido:1998}, which suggests a reduced splitting in a medium where chiral symmetry is partially restored. Medium modifications of $N(1535)$, including implications for $\eta$-mesic nuclei and the decay $N^* \to N\eta$, have been investigated in effective-model approaches, including parity-doublet models~\cite{Jido:2002,Suenaga:2017}. Within QCD sum rules, Ohtani, Gubler, and Oka combined parity projection with the maximum entropy method to study the nucleon and its lowest negative-parity state in nuclear matter up to normal nuclear density, and found that the nucleon residue decreases gradually, whereas that of the negative-parity state changes only slightly~\cite{Ohtani:2016}. For the vacuum excitation spectrum, finite-energy sum rules have been used to compute the masses of nucleon resonances starting from the Roper, with predictions that agree with experiment within the expected accuracy of about $10\%$~\cite{Nasrallah:2023}.

While individual aspects of the ground-state nucleon and selected excited states have been studied in vacuum~\cite{Ioffe:1981kw,Nasrallah:2023,Burkert:2019,Mahbub:2012,Matheus:2003,Jido:1996} and in medium~\cite{Cohen:1995review,Drukarev:2009,Azizi:2014,Jido:2002,Suenaga:2017} using various theoretical approaches, a unified QCD sum-rule analysis determining both the masses and the residues of the $1S$, $1P$, and $2S$ nucleon states simultaneously in vacuum and in nuclear matter has, to our knowledge, not yet been carried out. In this work, we address this gap within a common QCD sum-rule framework based on the general nucleon interpolating current and the two-point correlation function, including both parities in the hadronic representation and the excited states explicitly, and incorporating density-dependent quark, gluon, and mixed condensates together with the additional operators arising at finite baryon density. The working windows for the Borel mass parameter, continuum threshold, and current-mixing parameter are determined from standard pole-dominance and operator-product-expansion (OPE) convergence criteria. Finally, we compare the nuclear-matter results with their vacuum counterparts to quantify the density-induced shifts, and we discuss their implications for the partial restoration of chiral symmetry and for the parity splitting. 


\section{QCD sum rules for the nucleon, Roper and $N(1535)$ states in vacuum and nuclear matter}\label{II}

We denote by $N$, $N'$ and $N^*$ the $1S$, $2S$ and $1P$ states of the nucleon, which we identify with $N(939)$, the Roper resonance $N(1440)$ and $N(1535)$, respectively. Throughout, a star on a mass or a residue ($m^*$, $\lambda^*$) denotes the in-medium value, whereas $N^*$ labels the $1P$ state; quantities without a star are vacuum values. To obtain the QCD sum rules for the masses and residues of these states in nuclear matter, we consider the two-point correlation function
\begin{equation}\label{CorrelationFunction}
	\Pi(p)=i\int d^4x\, e^{ip\cdot x}\,
	\langle\Omega_0|\,\mathbf{T}\big[J(x)\,\bar{J}(0)\big]\,|\Omega_0\rangle ,
\end{equation}
where $p$ is the external four-momentum and $J$ is the interpolating current of the nucleon. Here $|\Omega_0\rangle$ denotes the ground state of cold, isospin-symmetric nuclear matter of density $\rho_N$; in the limit $\rho_N\to0$ it reduces to the QCD vacuum. For the proton, the general form of the current is
\begin{align}\label{InterpolatingCurrents}
	J(x) = 2\,\varepsilon_{abc}\Big\{&\big(u^{aT}(x)\,C\,d^{b}(x)\big)\gamma_{5}\,u^{c}(x) \nonumber \\
	&+\beta\big(u^{aT}(x)\,C\gamma_5\,d^{b}(x)\big)\,u^{c}(x)\Big\},
\end{align}
where $a,b,c$ are color indices, $C$ is the charge-conjugation matrix, and $\beta$ is an arbitrary mixing parameter; $\beta=-1$ corresponds to the Ioffe current~\cite{Ioffe:1981kw}. In isospin-symmetric matter, the results for the neutron are identical to those for the proton.

Since the nuclear medium is characterized by its four-velocity $u^\mu$ ($u\cdot u=1$), Lorentz covariance, parity and time-reversal invariance restrict the correlation function to three independent Dirac structures~\cite{Cohen:1995review},
\begin{equation}
	\Pi(p) = \Pi_{\slashed{p}}\,\slashed{p} + \Pi_{\slashed{u}}\,\slashed{u} + \Pi_{S}\,I ,
\end{equation}
where $I$ is the unit matrix in Dirac space and $\Pi_{i}$ are scalar functions of the invariants $p^2$ and $p\cdot u$. In the rest frame of the medium, $u^\mu=(1,\vec{0}\,)$ and $p\cdot u=p_0$. The $\slashed{u}$ structure vanishes in the vacuum limit $\rho_N\to0$. In the following, the sum rules are constructed from the coefficients of these three structures.

The correlation function is evaluated in two ways: in terms of hadronic degrees of freedom (hadronic representation) and in terms of quark and gluon degrees of freedom through the operator product expansion (OPE). The sum rules are obtained by matching the two representations via a dispersion relation, after applying a Borel transformation and subtracting the continuum contribution.


\subsection{Hadronic side}

To obtain the hadronic representation, we insert complete sets of intermediate states carrying the quantum numbers of the current $J$ and isolate the contributions of the $1S$, $2S$ and $1P$ nucleon states; both parities are included. Carrying out the integration over $x$, we obtain
\begin{align}\label{corre}
	\Pi^{\mathrm{Had}}(p)={}&-\sum_{h=N,N',N^*}\sum_{s}\nonumber\\
&\frac{\langle\Omega_0|J(0)|h,s\rangle\,\langle h,s|\bar{J}(0)|\Omega_0\rangle}{p^{*2}-m_{h}^{*2}}
	+\cdots ,
\end{align}
where $|h,s\rangle\equiv|h(p^*,s)\rangle$ denotes the quasiparticle state of the $1S$ ($h=N$), $2S$ ($h=N'$) or $1P$ ($h=N^*$) nucleon with spin $s$, $m_h^*$ is its modified mass in nuclear matter, and the ellipsis stands for higher states and the continuum. The kinetic momentum $p^*$ of the quasiparticle is related to the canonical momentum $p$ by $p^{*\mu}=p^\mu-\Sigma_\nu^\mu$, where $\Sigma_\nu^\mu$ is the vector self-energy introduced below. The matrix elements are parametrized as
\begin{align}\label{intcur}
	\langle\Omega_0|J(0)|N(p^*,s)\rangle&=\lambda_{N}^{*}\,u_{N}(p^*,s) , \nonumber \\
	\langle\Omega_0|J(0)|N'(p^*,s)\rangle&=\lambda_{N'}^{*}\,u_{N'}(p^*,s),\nonumber \\
	\langle\Omega_0|J(0)|N^*(p^*,s)\rangle&=\lambda_{N^{*}}^{*}\,\gamma_5\, u_{N^*}(p^*,s),
\end{align}
where $\lambda_{h}^{*}$ is the residue of the state $h$ in nuclear matter, taken to be real, and $u_{h}(p^*,s)$ is the corresponding Dirac spinor, normalized such that $\sum_s u_h(p^*,s)\bar{u}_h(p^*,s)=\slashed{p}^*+m_h^*$. The factor $\gamma_5$ in the last line accounts for the opposite parity of the $1P$ state. Using Eq.~\eqref{intcur} in Eq.~\eqref{corre} and summing over the spins, we obtain
\begin{align}\label{corre2}
	\Pi^{\mathrm{Had}}(p)={}&-\frac{\lambda_{N}^{*2}\,(\slashed{p}^*+m_{N}^{*})}{p^{*2}-m_{N}^{*2}}\nonumber\\
	&-\frac{\lambda_{N'}^{*2}\,(\slashed{p}^*+m_{N'}^{*})}{p^{*2}-m_{N'}^{*2}}\nonumber\\
	&-\frac{\lambda_{N^{*}}^{*2}\,(\slashed{p}^*-m_{N^*}^{*})}{p^{*2}-m_{N^*}^{*2}}+\cdots \nonumber\\
	={}&-\frac{\lambda_{N}^{*2}}{\slashed{p}^*-m_{N}^{*}}
	-\frac{\lambda_{N'}^{*2}}{\slashed{p}^*-m_{N'}^{*}}\nonumber\\
	&-\frac{\lambda_{N^{*}}^{*2}}{\slashed{p}^*+m_{N^*}^{*}}+\cdots .
\end{align}
The relative sign of the mass term in the $1P$ contribution follows from $\gamma_5(\slashed{p}^*+m^*)\gamma_5=-\slashed{p}^*+m^*$ and $\overline{\gamma_5 u}=-\bar{u}\gamma_5$.

The vector self-energy of the nucleon in nuclear matter~\cite{Cohen:1995review} is decomposed as
\begin{equation}\label{sigma1}
	\Sigma_{\nu}^{\mu}=\Sigma_{\nu}\,u^\mu+\Sigma'_{\nu}\,p^\mu ,
\end{equation}
where $\Sigma_{\nu}$ and $\Sigma'_{\nu}$ are constants. We neglect $\Sigma'_{\nu}$ because of its small contribution~\cite{Cohen:1995review}, and, as an approximation, we use the same $\Sigma_\nu$ for the three states. Working in the rest frame of the medium, $u^\mu=(1,\vec{0}\,)$, we then have $p^{*\mu}=p^\mu-\Sigma_\nu u^\mu$ and therefore
\begin{equation}
	\slashed{p}^*=\slashed{p}-\Sigma_\nu\slashed{u}\;\Rightarrow\;p^{*2}-m_h^{*2}=p^2-\mu_h^2,
\end{equation}
with
\begin{equation}\label{mu}
	\mu_{h}^2=m_{h}^{*2}-\Sigma_{\nu}^2+2\,p_{0}^{(h)}\Sigma_{\nu},
\end{equation}
where $p_{0}^{(h)}$ is the quasiparticle energy of the state $h$. Substituting these relations into the first line of Eq.~\eqref{corre2}, the hadronic representation takes the form
\begin{equation}
	\Pi^{\mathrm{Had}}(p)=\Pi^{\mathrm{Had}}_{\slashed{p}}\,\slashed{p}+\Pi^{\mathrm{Had}}_{\slashed{u}}\,\slashed{u}
	+\Pi^{\mathrm{Had}}_S\,I+\cdots,
\end{equation}
with the invariant functions
\begin{align}\label{PiHad}
	\Pi^{\mathrm{Had}}_{\slashed{p}}&=-\frac{\lambda_{N}^{*2}}{p^2-\mu_{N}^2}-\frac{\lambda_{N'}^{*2}}{p^2-\mu_{N'}^2}-\frac{\lambda_{N^{*}}^{*2}}{p^2-\mu_{N^*}^2},\nonumber \\
	\Pi^{\mathrm{Had}}_{\slashed{u}}&=\;\;\Sigma_{\nu}\Bigg[\frac{\lambda_{N}^{*2}}{p^2-\mu_{N}^2}+\frac{\lambda_{N'}^{*2}}{p^2-\mu_{N'}^2}+\frac{\lambda_{N^{*}}^{*2}}{p^2-\mu_{N^{*}}^2}\Bigg],
	\nonumber \\
	\Pi^{\mathrm{Had}}_S&=-\frac{\lambda_{N}^{*2}m_{N}^*}{p^2-\mu_{N}^2}-\frac{\lambda_{N'}^{*2}m_{N'}^*}{p^2-\mu_{N'}^2}+\frac{\lambda_{N^{*}}^{*2}m_{N^{*}}^*}{p^2-\mu_{N^{*}}^2}.
\end{align}
In the vacuum limit, $\Sigma_\nu\to0$, the $\slashed{u}$ structure vanishes and $\mu_h\to m_h$.

After a Wick rotation to Euclidean momenta ($p^2\to-Q^2$) and a Borel transformation with respect to $p^2$, using $\hat{B}\,[1/(\mu^2-p^2)]=e^{-\mu^2/M^2}$ and treating $p_0^{(h)}$ in Eq.~\eqref{mu} as a fixed parameter, we obtain
\begin{align}\label{BorelHad}
	\hat{B}\Pi^{\mathrm{Had}}_{\slashed{p}}={}&\lambda_{N}^{*2}e^{-\mu_{N}^2/M^2}+\lambda_{N'}^{*2}e^{-\mu_{N'}^2/M^2}\nonumber\\
	&+\lambda_{N^{*}}^{*2}e^{-\mu_{N^{*}}^2/M^2}, \nonumber \\
	\hat{B}\Pi^{\mathrm{Had}}_{\slashed{u}}={}&-\Sigma_{\nu}\Big[\lambda_{N}^{*2}e^{-\mu_{N}^2/M^2}+\lambda_{N'}^{*2}e^{-\mu_{N'}^2/M^2}\nonumber\\
	&+\lambda_{N^{*}}^{*2}e^{-\mu_{N^*}^2/M^2}\Big],\nonumber \\
	\hat{B}\Pi^{\mathrm{Had}}_S={}&\lambda_{N}^{*2}m_{N}^*e^{-\mu_{N}^2/M^2} +\lambda_{N'}^{*2}m_{N'}^*e^{-\mu_{N'}^2/M^2}\nonumber\\
	&-\lambda_{N^{*}}^{*2}m_{N^*}^*e^{-\mu_{N^*}^2/M^2},
\end{align}
where $M^2$ is the Borel parameter. The contributions of higher states and the continuum, omitted here, are accounted for below through the quark-hadron duality assumption.


\subsection{OPE side}

On the QCD side, the correlation function is evaluated in the deep Euclidean region, where it has the same decomposition as in the hadronic representation,
\begin{equation}
	\Pi^{\mathrm{OPE}}(p)=\Pi^{\mathrm{OPE}}_{\slashed{p}}\,\slashed{p}+\Pi^{\mathrm{OPE}}_{\slashed{u}}\,\slashed{u}+\Pi^{\mathrm{OPE}}_{S}\,I .
\end{equation}
Substituting the current of Eq.~\eqref{InterpolatingCurrents} into Eq.~\eqref{CorrelationFunction} and contracting the quark fields with Wick's theorem, we obtain
\begin{align}\label{correlation}
	\Pi^{\mathrm{OPE}}(p)={}&-4i\,\varepsilon_{abc}\,\varepsilon_{a'b'c'}
	\int d^4x\,e^{ip\cdot x}\nonumber\\
	&\times\big\{\mathcal{A}_0+\beta\,\mathcal{A}_1+\beta^2\mathcal{A}_2\big\},
\end{align}
where all propagators are evaluated at $x$ and
\begin{align}\label{Aterms}
	\mathcal{A}_0={}&\gamma_5S_u^{cb'}S'^{ba'}_dS_u^{ac'}\gamma_5\nonumber\\
	&-\gamma_5S_u^{cc'}\gamma_5\,\mathrm{Tr}\big[S_u^{ab'}S'^{ba'}_d\big],\nonumber\\
	\mathcal{A}_1={}&\gamma_5S_u^{cb'}\gamma_5S'^{ba'}_dS_u^{ac'}\nonumber\\
	&+S_u^{cb'}S'^{ba'}_d\gamma_5S_u^{ac'}\gamma_5\nonumber\\
	&-\gamma_5S_u^{cc'}\,\mathrm{Tr}\big[S_u^{ab'}\gamma_5S'^{ba'}_d\big]\nonumber\\
	&-S_u^{cc'}\gamma_5\,\mathrm{Tr}\big[S_u^{ab'}S'^{ba'}_d\gamma_5\big],\nonumber\\
	\mathcal{A}_2={}&S_u^{cb'}\gamma_5S'^{ba'}_d\gamma_5S_u^{ac'}\nonumber\\
	&-S_u^{cc'}\,\mathrm{Tr}\big[S_d^{ba'}\gamma_5S'^{ab'}_u\gamma_5\big].
\end{align}
Here $S'=CS^TC$, with $C$ the charge-conjugation matrix, and $S_q^{ab}(x)$ is
the light-quark propagator in nuclear matter, in the fixed-point gauge~\cite{Cohen:1995review,Reinders:1985},
\begin{align}\label{propagator}
	S_{q}^{ab}(x)\equiv{}&\langle\Omega_0|\,\mathbf{T}\big[q^a(x)\,\bar{q}^b(0)\big]|\Omega_0\rangle\nonumber\\
	={}&\frac{i}{2\pi^2}\,\delta^{ab}\,\frac{\slashed{x}}{(x^2)^2}
	-\frac{m_q}{4\pi^2}\,\delta^{ab}\,\frac{1}{x^2}\nonumber\\
	&+\chi^a_q(x)\,\bar{\chi}^b_q(0)\nonumber\\
	&-\frac{ig_s}{32\pi^2}\,F^{A}_{\mu\nu}(0)\,t^{A}_{ab}\,\frac{1}{x^2}\nonumber\\
	&\times\big[\slashed{x}\sigma^{\mu\nu}+\sigma^{\mu\nu}\slashed{x}\big]+\cdots ,
\end{align}
where $q$ stands for the $u$ or $d$ quark. The first two terms constitute the
free propagator including its leading quark-mass correction, whereas the
remaining terms account for the interaction of the quark with the nuclear
medium: $\chi^a_q$ and $\bar{\chi}^b_q$ are Grassmann-valued background quark
fields, $F^A_{\mu\nu}$ is the classical background gluon field, and
$t^A=\lambda^A/2$ are the color generators. The nonlocal matrix elements of the
background fields are Taylor-expanded around $x=0$, so that they reduce to the
in-medium quark, gluon and mixed condensates, together with the additional
operators that appear at finite density.

Since the interpolating current and the correlation function are identical to
those of Ref.~\cite{Azizi:2014}, the OPE invariant functions
$\Pi^{\mathrm{OPE}}_i$, which depend on $p^2$, $p_0$ and $\rho_N$ and include the spectral
densities and condensate contributions, coincide with the expressions given
there, up to the overall sign convention of the hadronic side fixed below. The explicit expression for the $\slashed{p}$ structure is given in Appendix~\ref{app:ope}.

The values of the condensates and their dependence on the nucleon density
are summarized in Sec.~\ref{III}.

The invariant functions $\Pi^{\mathrm{OPE}}_i$ ($i=\slashed{p},\slashed{u},S$) are obtained after the Fourier transformation to momentum space. To suppress the contributions of higher states and the continuum, we apply a Borel transformation with respect to $p^2$ and invoke quark-hadron duality, which amounts to subtracting the continuum above the threshold $s_0$:
\begin{align}\label{OPEBorel}
	\hat{B}\Pi^{\mathrm{OPE}}_{i}(M^2,s_0)={}&\int_{s_{\min}}^{s_0}ds\,\rho_{i}(s)\,e^{-s/M^2}\nonumber\\
	&+\hat{B}\Pi^{\mathrm{cond}}_{i}(M^2,s_0).
\end{align}
Here $\rho_i(s)=\pi^{-1}\,\mathrm{Im}\,\Pi_i^{\mathrm{pert}}(s)$ are the spectral densities of the perturbative contributions, $s_{\min}$ is the threshold of the perturbative cut, and $\Pi^{\mathrm{cond}}_i$ collects the condensate contributions, which depend on $\rho_N$ and, through the continuum subtraction, in part also on $s_0$. As in the hadronic part, $p_0$ is treated as a fixed parameter in the Borel transformation.

The overall sign of the OPE side is fixed by the hadronic representation: with $\hat{B}\,[1/(\mu^2-p^2)]=e^{-\mu^2/M^2}$, the $\slashed{p}$ structure in Eq.~\eqref{BorelHad} is a sum of positive terms, so that the hadronic spectral density is positive; the OPE side is normalized accordingly, which ensures $\lambda_h^{*2}>0$.

The expressions obtained from the QCD and phenomenological sides are then matched through dispersion relations by equating the coefficients of the corresponding Lorentz structures, namely, $\slashed{p}$, $\slashed{u}$ and $I$. Consequently, the QCD sum rule relations for the quantities of interest take the following forms:
\begin{align}
	\hat{B}\Pi^{\mathrm{OPE}}_{\slashed{p}}(M^2,s_0)={}&\lambda_{N}^{*2}e^{-\mu_{N}^2/M^2}+\lambda_{N'}^{*2}e^{-\mu_{N'}^2/M^2}\nonumber\\
	&+\lambda_{N^{*}}^{*2}e^{-\mu_{N^{*}}^2/M^2},\label{SRp}\\
	\hat{B}\Pi^{\mathrm{OPE}}_{\slashed{u}}(M^2,s_0)={}&-\Sigma_{\nu}\Big[\lambda_{N}^{*2}e^{-\mu_{N}^2/M^2}+\lambda_{N'}^{*2}e^{-\mu_{N'}^2/M^2}\nonumber\\
	&+\lambda_{N^{*}}^{*2}e^{-\mu_{N^*}^2/M^2}\Big],\label{SRu}\\
	\hat{B}\Pi^{\mathrm{OPE}}_{S}(M^2,s_0)={}&\lambda_{N}^{*2}m_{N}^*e^{-\mu_{N}^2/M^2}+\lambda_{N'}^{*2}m_{N'}^*e^{-\mu_{N'}^2/M^2}\nonumber\\
	&-\lambda_{N^{*}}^{*2}m_{N^*}^*e^{-\mu_{N^*}^2/M^2}.\label{SRS}
\end{align}
At each stage, only the terms lying below the continuum threshold $s_0^{(k)}$ are retained on the right-hand sides.
We now describe the procedure used to construct the QCD sum rules for the masses and residues of the ground and excited states using the $\slashed{p}$ structure. Since this structure receives contributions of both parities with the same sign, it does not by itself distinguish the two parities. The poles are therefore labeled according to the ordering of their masses and thresholds, and the extracted $N'$ and $N^*$ parameters are effective pole parameters that may also absorb nearby states with the same quantum numbers. For brevity, we define
\begin{align}
	\hat\Pi^{(k)}_{i}(M^2)&\equiv\hat{B}\Pi^{\mathrm{OPE}}_{i}(M^2,s_0^{(k)}), \nonumber \\
	\mathcal{D}&\equiv\frac{\partial}{\partial(-1/M^2)} .
\end{align}
The procedure consists of three successive stages, each with its own continuum threshold, $s_0^{(1)}<s_0^{(2)}<s_0^{(3)}$.

\emph{Stage 1: ground state.} At the first stage, we extract the mass and residue of the ground state alone. For this purpose, we adopt the ground state + continuum approximation, treating the second and third terms on the right-hand side of Eq.~\eqref{SRp} as continuum contributions. Accordingly, the continuum threshold $s_0^{(1)}$ is chosen between the ground-state mass and the mass of the first excited state, so that the phenomenological side retains only the ground-state contribution. Retaining the first term on the right-hand side of Eq.~\eqref{SRp}, we have
\begin{equation}\label{stage1}
	\lambda_N^{*2}\,e^{-\mu_N^2/M^2}=\hat\Pi^{(1)}_{\slashed{p}}(M^2).
\end{equation}
To derive the mass sum rule, we eliminate $\lambda_N^{*2}$ from this equation by applying $\mathcal{D}$ to both sides, that is, by differentiating with respect to $-1/M^2$, and dividing the resulting equation by Eq.~\eqref{stage1}:
\begin{equation}\label{ratio}
	\mu_N^2=\frac{\mathcal{D}\,\hat\Pi^{(1)}_{\slashed{p}}(M^2)}{\hat\Pi^{(1)}_{\slashed{p}}(M^2)} .
\end{equation}
In principle, the vector self-energy could be extracted from the ratio of the $\slashed{u}$ and $\slashed{p}$ sum rules, $\Sigma_\nu=-\hat\Pi^{(1)}_{\slashed{u}}/\hat\Pi^{(1)}_{\slashed{p}}$. In the present analysis, however, we do not determine $\Sigma_\nu$ from the sum rules but adopt it as an input, taking its value from Ref.~\cite{Cohen:1995review}, as specified in Eq.~\eqref{SigmaNu} below. The sum rules then determine $\mu_N$ and $\lambda_N^*$, and the in-medium mass follows from Eq.~\eqref{mu} for the given $\Sigma_\nu$,
\begin{equation}\label{mstar1}
	m_N^{*2}=\mu_N^2+\Sigma_\nu^2-2\,p_0^{(N)}\Sigma_\nu ,
\end{equation}
and the residue follows from Eq.~\eqref{stage1}, $\lambda_N^{*2}=e^{\mu_N^2/M^2}\,\hat\Pi^{(1)}_{\slashed{p}}(M^2)$. In the numerical evaluation, $\Sigma_\nu$ is taken at the same value of $M^2$ as the other quantities.

\emph{Stage 2: $2S$ state (Roper resonance).} At the second stage, after determining the mass and residue of the ground state, we raise the continuum threshold to $s_0^{(2)}$ so as to include the first radial excitation, the $2S$ state, on the phenomenological side. Here, the first and second terms on the right-hand side of Eq.~\eqref{SRp} are retained, corresponding to the ground and $2S$ states, respectively. Thus, the third term, associated with the $1P$ state, is incorporated into the continuum, and the ground state + first radially excited state + continuum prescription is adopted:
\begin{align}\label{stage2}
	\lambda_{N'}^{*2}\,e^{-\mu_{N'}^2/M^2}=\hat\Pi^{(2)}_{\slashed{p}}(M^2)-\lambda_N^{*2}\,e^{-\mu_N^2/M^2}.
\end{align}

Since the mass and residue of the ground state have already been determined, the only remaining unknown quantities are those of the $2S$ state. In Eq.~\eqref{stage2}, $\lambda_N^*$ and $\mu_N$ are treated as constants, namely the values obtained in Stage~1 at the central value of $s_0^{(1)}$ and averaged over the Borel window. The two parameters of the $2S$ state are then extracted by applying the same procedure as for the ground state: denoting the right-hand side of Eq.~\eqref{stage2} by $F_{N'}(M^2)$, we obtain $\mu_{N'}^2=\mathcal{D}F_{N'}(M^2)/F_{N'}(M^2)$, where $\mathcal{D}F_{N'}=\mathcal{D}\hat\Pi^{(2)}_{\slashed{p}}-\lambda_N^{*2}\mu_N^2\,e^{-\mu_N^2/M^2}$. The mass $m_{N'}^*$ then follows from Eq.~\eqref{mu} with $p_0^{(N')}$, in analogy with Eq.~\eqref{mstar1}, and the residue $\lambda_{N'}^*$ from Eq.~\eqref{stage2}.

\emph{Stage 3: $1P$ state, $N(1535)$.} In the final stage, we employ the ground state + first radially excited state + first orbitally excited state + continuum prescription to determine the mass and residue of the $1P$ state. This is achieved by further increasing the continuum threshold to $s_0^{(3)}$ and taking the previously obtained ground-state and $2S$ parameters as input quantities, which, as in Stage~2, are treated as $M^2$-independent constants:
\begin{align}\label{stage3}
\lambda_{N^*}^{*2}\,e^{-\mu_{N^*}^2/M^2} = \,& \,\hat\Pi^{(3)}_{\slashed{p}}(M^2)-\lambda_N^{*2}\,e^{-\mu_N^2/M^2}\nonumber \\
&-\lambda_{N'}^{*2}\,e^{-\mu_{N'}^2/M^2}.
\end{align}
The unknowns $\mu_{N^*}$ and $\lambda_{N^*}^*$ are extracted with the same ratio technique, with the right-hand side of Eq.~\eqref{stage3} denoted by $F_{N^*}(M^2)$ and
\begin{align}
	\mathcal{D}F_{N^*}={}&\mathcal{D}\hat\Pi^{(3)}_{\slashed{p}}-\lambda_N^{*2}\mu_N^2\,e^{-\mu_N^2/M^2}\nonumber\\
	&-\lambda_{N'}^{*2}\mu_{N'}^2\,e^{-\mu_{N'}^2/M^2},
\end{align}
followed by $m_{N^*}^*$ from Eq.~\eqref{mu} with $p_0^{(N^*)}$. Because each stage uses the results of the previous one, the uncertainties of the earlier stages enter the later ones.


\section{Numerical analysis}\label{III}

In this section, we present the numerical analysis of the masses and residues of the ground state ($1S$), the first radial excitation ($2S$, the Roper resonance) and the first orbital excitation ($1P$, $N(1535)$) of the nucleon in vacuum and in nuclear matter. The input parameters, including the vacuum values and the linear-density coefficients of the condensates, are collected in Table~\ref{tab:Parameter}; they are the same as in our earlier nucleon analysis~\cite{Azizi:2014} unless stated otherwise. The quasiparticle energies $p_0^{(h)}$ entering Eq.~\eqref{mu} are fixed at the physical masses of the corresponding states.
\begin{table*}[t]
	\centering
	\caption{Input parameters of the numerical analysis, grouped by origin. The vacuum values and the linear-density coefficients of the condensates follow Refs.~\cite{Cohen:1995review,Jin:1992id}, the quark masses Ref.~\cite{ParticleDataGroup:2022pth}; the quasiparticle energies $p_0^{(h)}$ are specific to this work. All density-dependent quantities are given in the linear-density approximation, with $\rho_N^{\mathrm{sat}}=(0.11~\mathrm{GeV})^3$. The unit column refers to the condensate itself.}
	\label{tab:Parameter}
	\footnotesize
	\renewcommand{\arraystretch}{1.15}
	\setlength{\tabcolsep}{8pt}
	\begin{tabular}{llll}
		\toprule
		Quantity & Value / parametrization & Unit & Remark \\
		\midrule
		\multicolumn{4}{l}{\emph{Hadronic parameters}} \\
		$p_0^{(N)},\,p_0^{(N')},\,p_0^{(N^*)}$ & $0.938,\;1.440,\;1.535$ & GeV & this work; physical masses \\
		$\rho_N^{\mathrm{sat}}$ & $(0.11~\mathrm{GeV})^3$ & GeV$^3$ & nuclear saturation density ($\approx0.17~\mathrm{fm}^{-3}$) \\
		$\sigma_N$ & $0.045$ & GeV & pion-nucleon sigma term \\
		\midrule
		\multicolumn{4}{l}{\emph{Quark masses}} \\
		$m_u$ & $2.16\pm0.04$ & MeV & current mass, PDG~\cite{ParticleDataGroup:2022pth} \\
		$m_d$ & $4.7\pm0.04$ & MeV & current mass, PDG~\cite{ParticleDataGroup:2022pth} \\
		$m_q$ & $\tfrac{1}{2}(m_u+m_d)$ & MeV & average light-quark mass \\
		\midrule
		\multicolumn{4}{l}{\emph{Vacuum condensates}} \\
		$\langle\bar{q}q\rangle_0$ & $(-0.241)^3$ & GeV$^3$ & vacuum quark condensate \\
		$\langle\bar{q}g_s\sigma Gq\rangle_0$ & $m_0^2\langle\bar{q}q\rangle_0$, $\;m_0^2=0.8~\mathrm{GeV}^2$ & GeV$^5$ & vacuum mixed condensate \\
		$\langle\frac{\alpha_s}{\pi}G^2\rangle_0$ & $(0.33\pm0.04)^4$ & GeV$^4$ & vacuum gluon condensate \\
		\midrule
		\multicolumn{4}{l}{\emph{Density-dependent condensates}} \\
		$\langle q^{\dagger}q\rangle_{\rho_N}$ & $\tfrac{3}{2}\rho_N$ & GeV$^3$ & quark number density per flavor \\
		$\langle\bar{q}q\rangle_{\rho_N}$ & $\langle\bar{q}q\rangle_0+\dfrac{\sigma_N}{2m_q}\rho_N$ & GeV$^3$ & linear density approximation via $\sigma_N$ \\
		$\langle q^{\dagger}iD_0q\rangle_{\rho_N}$ & $0.18~\mathrm{GeV}\,\rho_N$ & GeV$^4$ & quark energy density, linear in $\rho_N$ \\
		$\langle\bar{q}iD_0q\rangle_{\rho_N}$ & $\tfrac{3}{2}m_q\rho_N\simeq0$ & GeV$^4$ & suppressed by $m_q$; neglected \\
		$\langle q^{\dagger}g_s\sigma Gq\rangle_{\rho_N}$ & $-0.33~\mathrm{GeV}^2\,\rho_N$ & GeV$^5$ & mixed quark-gluon, linear in $\rho_N$ \\
		$\langle\bar{q}g_s\sigma Gq\rangle_{\rho_N}$ & $\langle\bar{q}g_s\sigma Gq\rangle_0+3~\mathrm{GeV}^2\,\rho_N$ & GeV$^5$ & vacuum value plus linear density term \\
		$\langle\bar{q}iD_0iD_0q\rangle_{\rho_N}$ & $0.3~\mathrm{GeV}^2\,\rho_N-\tfrac{1}{8}\langle\bar{q}g_s\sigma Gq\rangle_{\rho_N}$ & GeV$^5$ & fixed through the mixed condensate \\
		$\langle q^{\dagger}iD_0iD_0q\rangle_{\rho_N}$ & $0.031~\mathrm{GeV}^2\,\rho_N-\tfrac{1}{12}\langle q^{\dagger}g_s\sigma Gq\rangle_{\rho_N}$ & GeV$^5$ & fixed through the mixed condensate \\
		$\langle\frac{\alpha_s}{\pi}G^2\rangle_{\rho_N}$ & $\langle\frac{\alpha_s}{\pi}G^2\rangle_0-0.65~\mathrm{GeV}\,\rho_N$ & GeV$^4$ & gluon condensate decreases with density \\
		\bottomrule
	\end{tabular}
\end{table*}

For the vector self-energy of the nucleon in the nuclear medium, we adopt the expression of Ref.~\cite{Cohen:1995review} as an input. In that work, $\Sigma_\nu$ is obtained from the ratio of the $\slashed{u}$ and $\slashed{p}$ sum rules of the Ioffe current, retaining only the quasinucleon pole and the leading term of the OPE. The leading term of the $\slashed{p}$ structure is independent of the density, whereas that of the $\slashed{u}$ structure is proportional to the quark number density, $\langle q^\dagger q\rangle_{\rho_N}=\tfrac{3}{2}\rho_N$. Their ratio gives
\begin{equation}\label{SigmaNu}
	\Sigma_\nu=\frac{32\pi^2}{M^2}\,\rho_N ,
\end{equation}
where $M^2$ is the Borel parameter. We use this simplified expression instead of extracting $\Sigma_\nu$ from the sum rules of the present analysis. Consequently, $\Sigma_\nu$ is not a prediction of the present analysis. It is also not derived for the excited states: since Eq.~\eqref{SigmaNu} was obtained for the nucleon ground state with the Ioffe current, its use for $N'$ and $N^*$, with the same value for the three states and without dependence on the mixing parameter $\beta$, is an assumption of this work, which is consistent with our restriction to the Ioffe point. The $\beta$ dependence of the in-medium masses thus arises only through $\mu_h$ in Eq.~\eqref{mu}. At $\rho_N=\rho_N^{\mathrm{sat}}$, Eq.~\eqref{SigmaNu} gives $\Sigma_\nu\simeq0.35$, $0.28$ and $0.23~\mathrm{GeV}$ at $M^2=1.2$, $1.5$ and $1.8~\mathrm{GeV}^2$, respectively, which is of the size expected from relativistic mean-field phenomenology~\cite{Cohen:1995review}.

Besides these inputs, the sum rules depend on three auxiliary parameters: the continuum thresholds $s_0^{(k)}$, the Borel parameter $M^2$ and the mixing parameter $\beta$. Their working windows are determined by the standard criteria of the method: the results should be weakly dependent on the auxiliary parameters, the pole contribution should be sufficiently large, and the OPE should converge.

The continuum threshold is state dependent, since at each stage a different set of states is retained on the phenomenological side while the remaining ones are represented by the continuum. At the first stage only the ground state is kept, so that $s_0^{(1)}$ must lie above the squared mass of the ground state and below the onset of the excited states. At the second and third stages, the $2S$ and $1P$ states, respectively, are moved from the continuum to the pole terms, so that the threshold has to be raised accordingly, $s_0^{(1)}<s_0^{(2)}<s_0^{(3)}$. A single threshold common to the three states would either leave the excited states in the continuum of the ground-state sum rule or retain them in the pole terms where they are not to be extracted. We adopt the following intervals for the continuum thresholds of the $N$, $N'$ and $N^*$ states:
\begin{align}\label{s0}
	s_0^{(1)}&\in[1.40,\,1.70]~\mathrm{GeV}^2 \, (N),\nonumber\\
	s_0^{(2)}&\in[3.00,\,3.30]~\mathrm{GeV}^2 \, (N'),\nonumber\\
	s_0^{(3)}&\in[3.60,\,3.90]~\mathrm{GeV}^2 \, (N^*).
\end{align}
The variations of the results within these intervals are included in the uncertainties of Table~\ref{tab:results}. We note that $\sqrt{s_0^{(2)}}\simeq1.73$--$1.82~\mathrm{GeV}$ lies above the mass of $N(1535)$. Since the $\slashed{p}$ structure does not distinguish the two parities, the second-stage pole has to be regarded as an effective one (see the limitations listed at the end of this section).
\begin{figure}[t]
	\centering
	\includegraphics[width=\columnwidth]{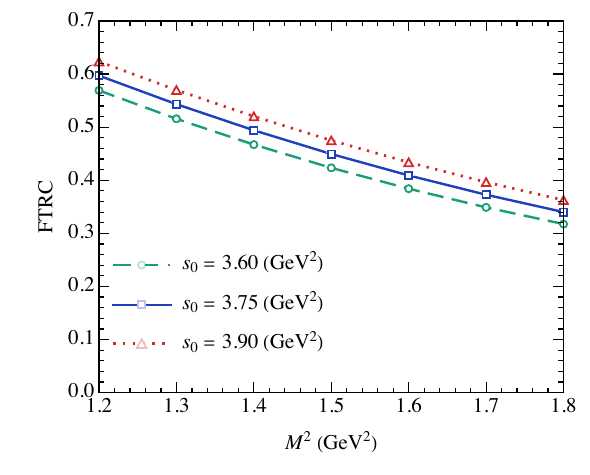}
	\caption{Dependence of the first three resonances contribution (FTRC), Eq.~\eqref{FTRC}, to the $\slashed{p}$ sum rule on the Borel parameter $M^2$, for $s_0^{(3)}=3.60$, $3.75$ and $3.90~\mathrm{GeV}^2$.}
	\label{fig:FTRC}
\end{figure}

The upper limit of the Borel parameter is fixed by the condition that the first three resonances contribution (FTRC) dominate over the contributions of the higher excited states and the continuum. For this purpose, we evaluate the ratio of the continuum-subtracted to the full Borel-transformed OPE amplitude of the $\slashed{p}$ structure,
\begin{equation}\label{FTRC}
	\mathrm{FTRC}(M^2)=\frac{\hat{B}\Pi^{\mathrm{OPE}}_{\slashed{p}}(M^2,s_0^{(3)},\beta)}{\hat{B}\Pi^{\mathrm{OPE}}_{\slashed{p}}(M^2,\infty,\beta)} ,
\end{equation}
where, by Eq.~\eqref{stage3}, the numerator equals the sum of the pole terms of $N$, $N'$ and $N^*$. Dominance of the FTRC corresponds to $\mathrm{FTRC}>50\%$, and the requirement of the largest possible FTRC favors the lower part of the Borel window. The FTRC is shown in Fig.~\ref{fig:FTRC}. It decreases with increasing $M^2$, from $0.57$--$0.62$ at $M^2=1.2~\mathrm{GeV}^2$ to $0.32$--$0.36$ at $M^2=1.8~\mathrm{GeV}^2$, depending on $s_0^{(3)}$, and it exceeds $50\%$ only for $M^2\lesssim1.33$--$1.45~\mathrm{GeV}^2$. In the upper part of the window, the dominance of the FTRC is therefore not satisfied, and the results there are more sensitive to the continuum model. We keep the common window given below as a compromise with the lower limit set by the convergence of the OPE, and we take the corresponding sensitivity into account only through the variation of $M^2$ in the uncertainties of Table~\ref{tab:results}.

\begin{figure}[t]
	\centering
	\includegraphics[width=\columnwidth]{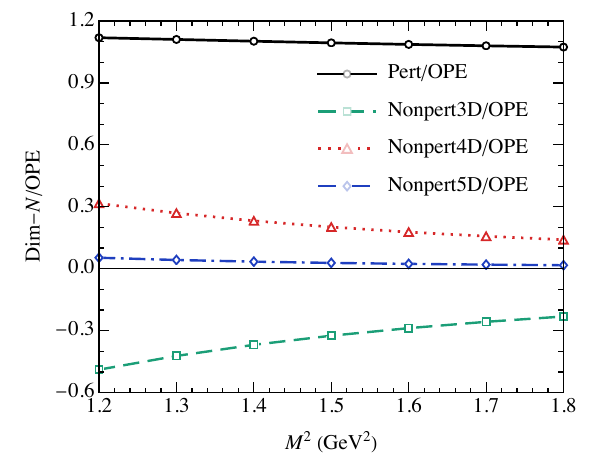}
	\caption{Dependence of the ratios of the perturbative and the dimension-3, dimension-4 and dimension-5 nonperturbative contributions to the total OPE of the $\slashed{p}$ structure on the Borel parameter, at $\rho_N=\rho_N^{\mathrm{sat}}$, $\cos\theta=-0.71$ and $s_0^{(3)}=3.90~\mathrm{GeV}^2$. The ratios add up to one.}
	\label{fig:OPE}
\end{figure}

The lower limit of $M^2$ is determined by requiring that the perturbative contribution dominate over the nonperturbative ones and that the contributions of the highest-dimensional operators remain small, which ensures the convergence of the OPE. As shown in Fig.~\ref{fig:OPE}, at the lower limit $M^2=1.2~\mathrm{GeV}^2$ the perturbative term amounts to $112\%$ of the total OPE, while the dimension-3, dimension-4 and dimension-5 contributions amount to $-49\%$, $+32\%$ and $+5\%$, respectively; at $M^2=1.8~\mathrm{GeV}^2$ the corresponding values are $107\%$, $-23\%$, $+14\%$ and $+2\%$. The dimension-3 and dimension-4 terms are sizable at the lower limit and partially cancel each other, whereas the dimension-5 term is small, and the magnitudes of all nonperturbative contributions decrease with increasing $M^2$.

With the nice convergence of the OPE, we adopt the common working interval
\begin{equation}
	1.20~\mathrm{GeV}^2\leq M^2\leq1.80~\mathrm{GeV}^2
\end{equation}
for the $N$, $N'$ and $N^*$ states.

\begin{figure}[t]
	\centering
	\includegraphics[width=\columnwidth]{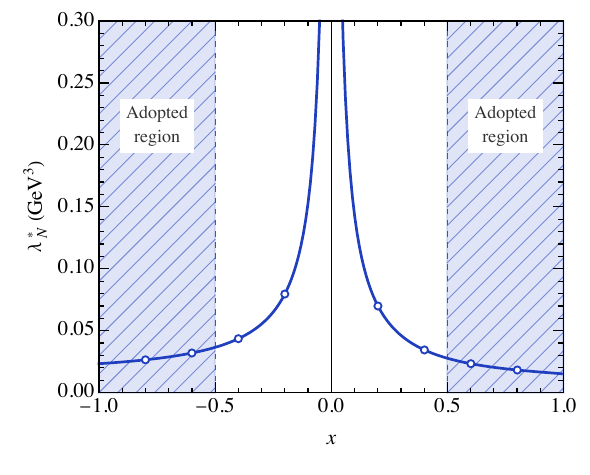}
	\caption{Dependence of the in-medium residue of the nucleon, $\lambda_N^{*}$, on $x=\cos\theta$, with $\beta=\tan\theta$, at $\rho_N=\rho_N^{\mathrm{sat}}$, $s_0^{(1)}=1.55~\mathrm{GeV}^2$, and $M^2=1.5~\mathrm{GeV}^2$. The shaded and hatched bands, $-1\le x\le-0.5$ and $0.5\le x\le 1$, mark the regions adopted for the mixing parameter, in which the residue varies moderately (see text).}
	\label{fig:beta}
\end{figure}

The working region of the mixing parameter, parametrized as $\beta=\tan\theta$, is determined by studying the dependence of the in-medium residue $\lambda_N^{*}$ of the nucleon on $x=\cos\theta$ at the central values of the continuum threshold $s_0^{(1)}$ and the Borel parameter $M^2$ within their respective working windows. The results are shown in Fig.~\ref{fig:beta}; the residues $\lambda_{N'}^{*}$ and $\lambda_{N^*}^{*}$ of the excited states show the same dependence on $x$, and the corresponding figures are not shown.

As shown in Fig.~\ref{fig:beta}, the residue of the nucleon diverges as $x\to0$ ($\theta=\pi/2$, $|\beta|\to\infty$), and the same holds for the excited states. This divergence reflects the normalization of the current: since $J=J_1+\beta J_2=(\cos\theta)^{-1}(\cos\theta\,J_1+\sin\theta\,J_2)$, where $J_1$ and $J_2$ denote the two terms of Eq.~\eqref{InterpolatingCurrents}, the residue contains the factor $1/\cos\theta$ and is therefore singular at $\cos\theta=0$. Away from this point, the residues decrease rapidly with $|x|$ and vary much less, in the regions
\begin{equation}
	-1\leq x\leq-0.5 \quad \text{and} \quad 0.5\leq x\leq1 ,
\end{equation}
which correspond to $|\beta|\leq\sqrt{3}$. In these regions, $\lambda_N^{*}$ changes by a factor of about $1.6$ for $x<0$ and $1.8$ for $x>0$ (Fig.~\ref{fig:beta}); after removing the factor $1/|\cos\theta|$, the product $\lambda_N^{*}|\cos\theta|$ varies by about $28\%$ for $-1\leq x\leq-0.5$ and by about $9\%$ for $0.5\leq x\leq1$. The regions contain the Ioffe value $\beta=-1$ ($x=-1/\sqrt{2}\simeq-0.71$, $\theta=3\pi/4$). To reduce the dependence on the unphysical mixing parameter, we restrict $\beta$ to these regions and fix the subsequent analysis at the Ioffe point, $\cos\theta=-0.71$. At this point, the residues of the $N'$ and $N^*$ states are about $1.6$ and $1.9$ times larger, respectively, than that of the $N$ state in the central values (Table~\ref{tab:results}).

\begin{figure*}[!tp]
	\centering
	\includegraphics[width=0.48\textwidth]{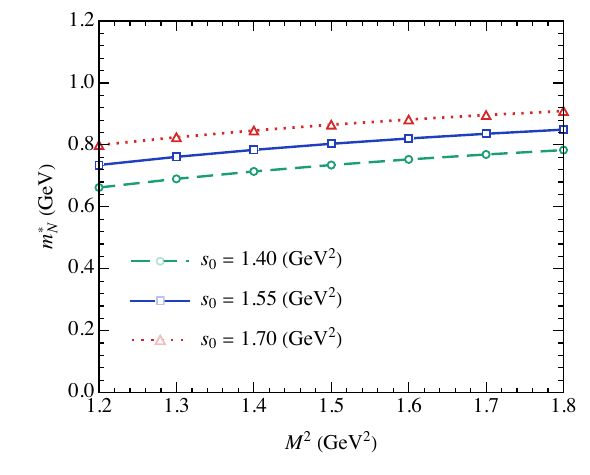}\hfill
	\includegraphics[width=0.48\textwidth]{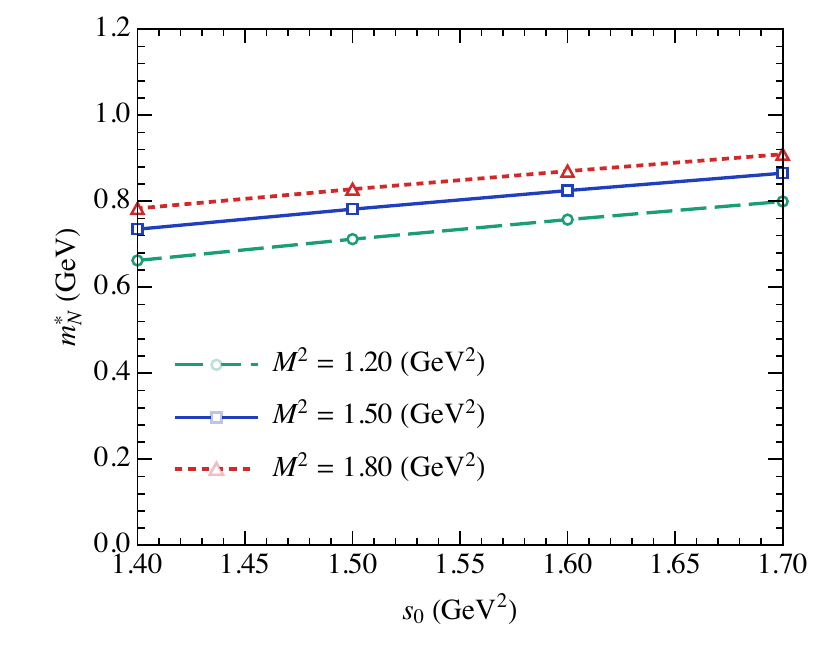}\\[1.0ex]
	\includegraphics[width=0.48\textwidth]{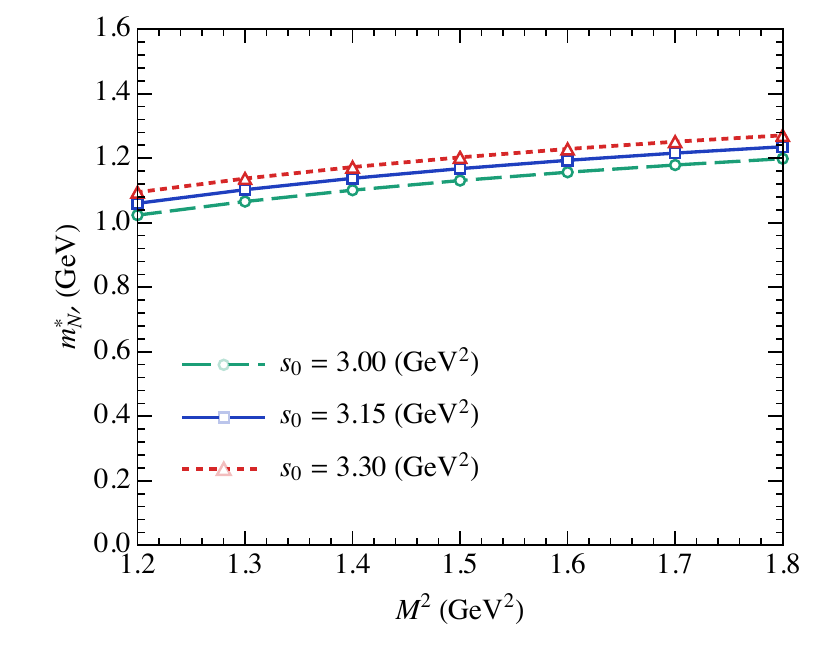}\hfill
	\includegraphics[width=0.48\textwidth]{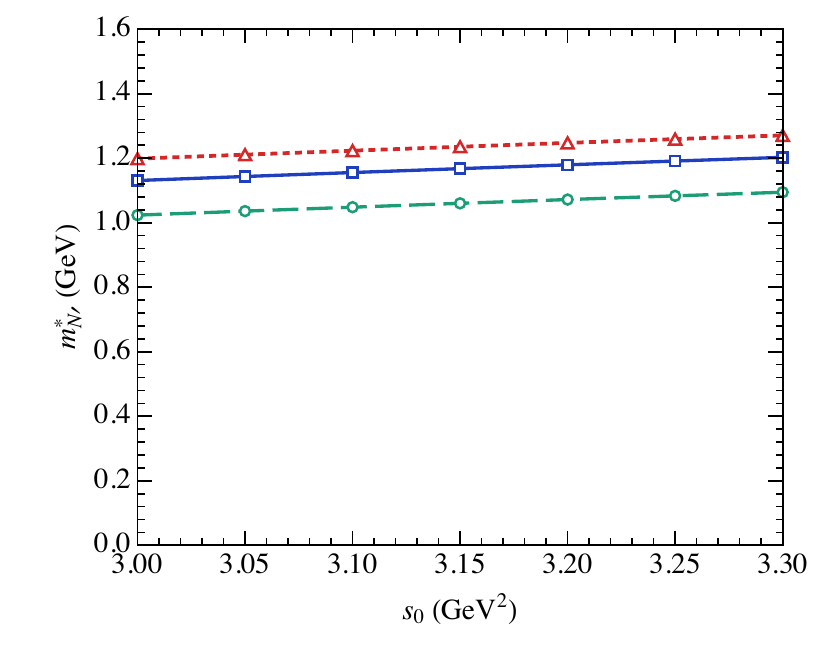}\\[1.0ex]
	\includegraphics[width=0.48\textwidth]{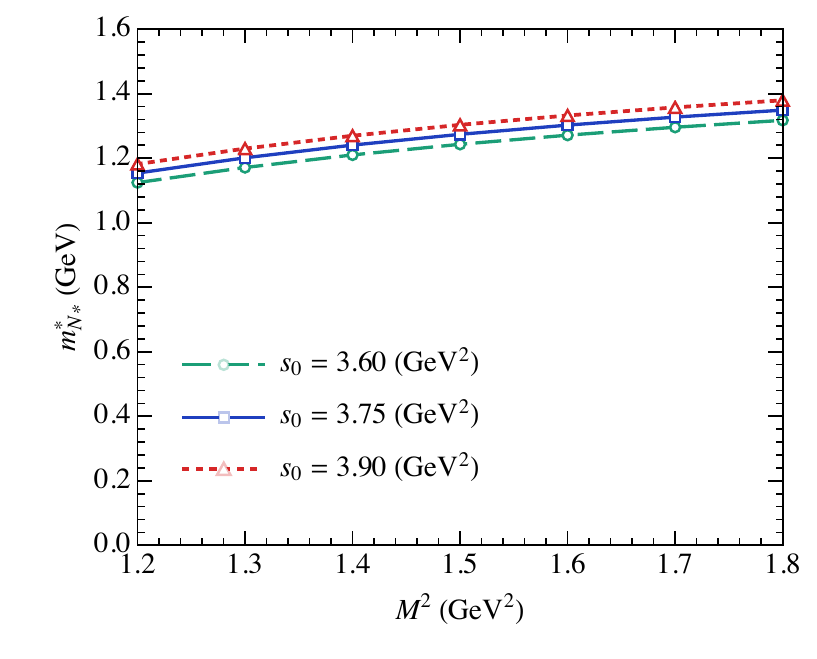}\hfill
	\includegraphics[width=0.48\textwidth]{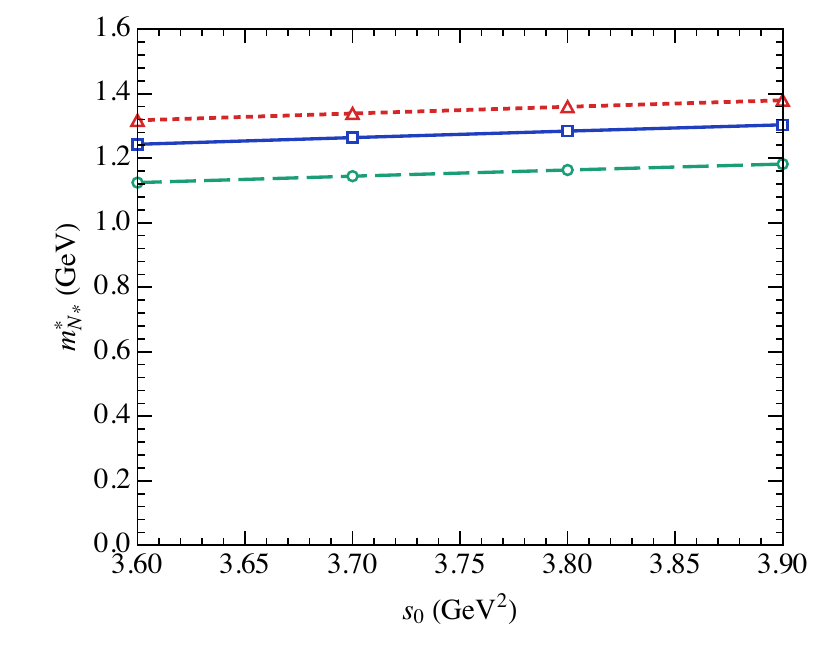}
	\caption{In-medium masses $m^*$ at $\rho_N=\rho_N^{\mathrm{sat}}$ and $\cos\theta=-0.71$ for the $N$ (top), $N'$ (middle) and $N^*$ (bottom) states. Left column: dependence on the Borel parameter $M^2$ for three values of $s_0$ (in $\mathrm{GeV}^2$, see the legends). Right column: dependence on $s_0$ for $M^2=1.20$ (dashed), $1.50$ (solid) and $1.80~\mathrm{GeV}^2$ (dotted).}
	\label{fig:masses}
\end{figure*}

\begin{figure*}[!tp]
	\centering
	\includegraphics[width=0.48\textwidth]{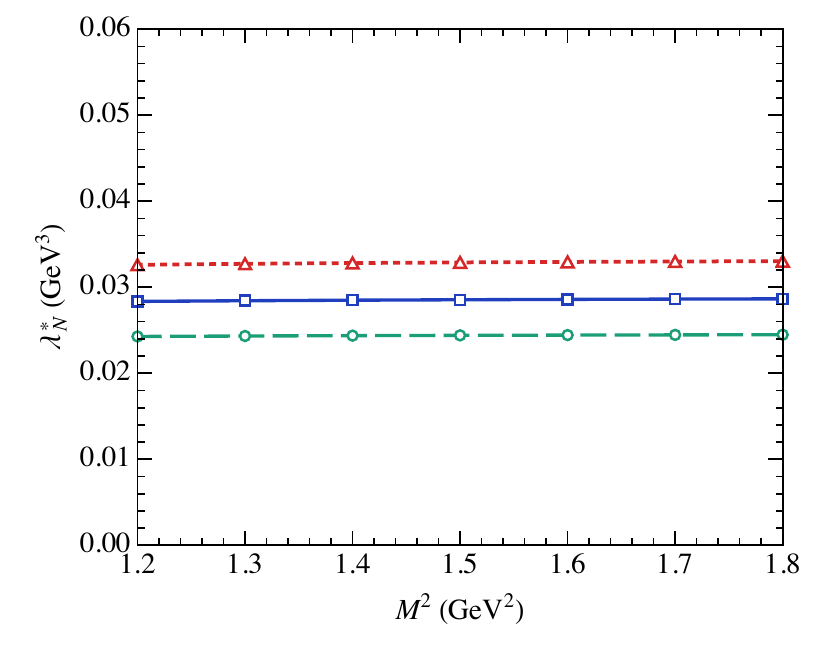}\hfill
	\includegraphics[width=0.48\textwidth]{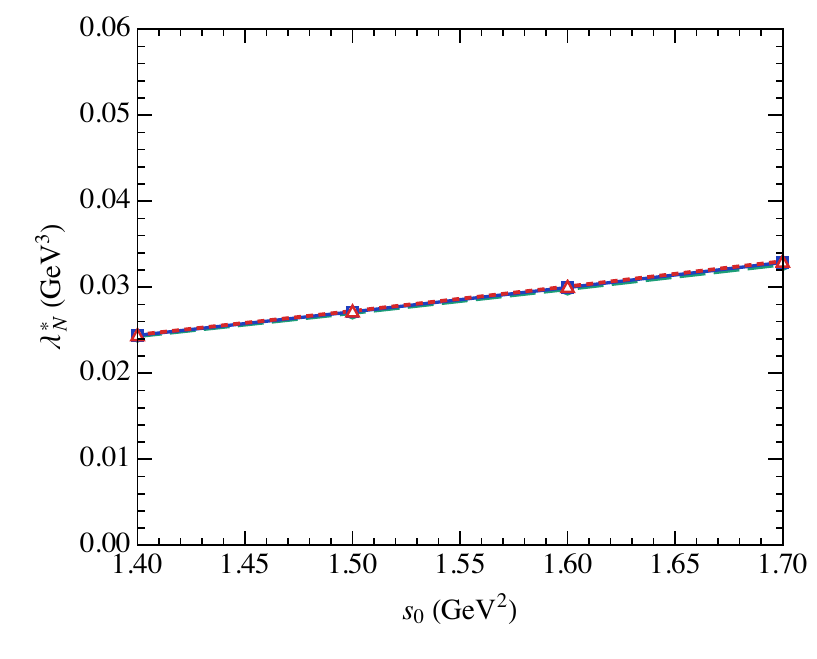}\\[1.0ex]
	\includegraphics[width=0.48\textwidth]{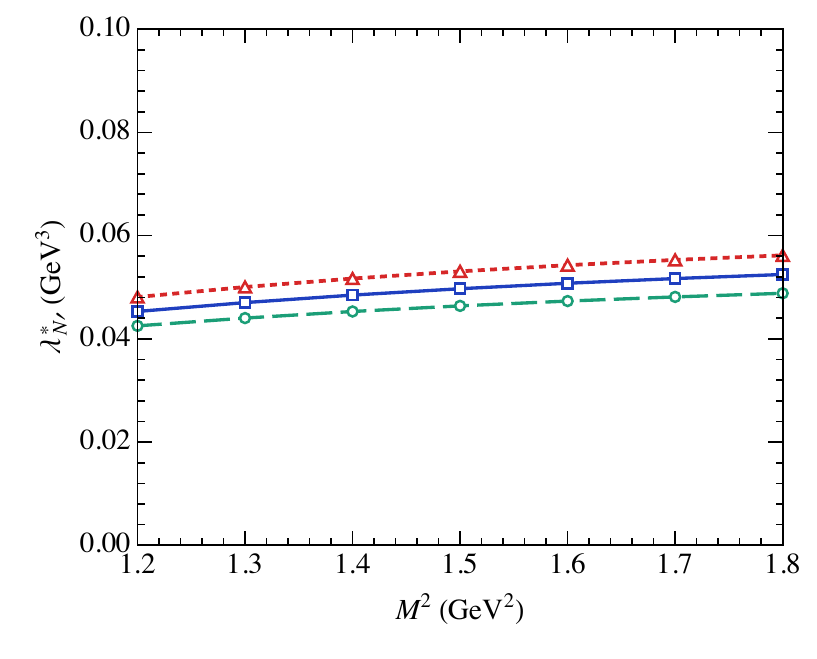}\hfill
	\includegraphics[width=0.48\textwidth]{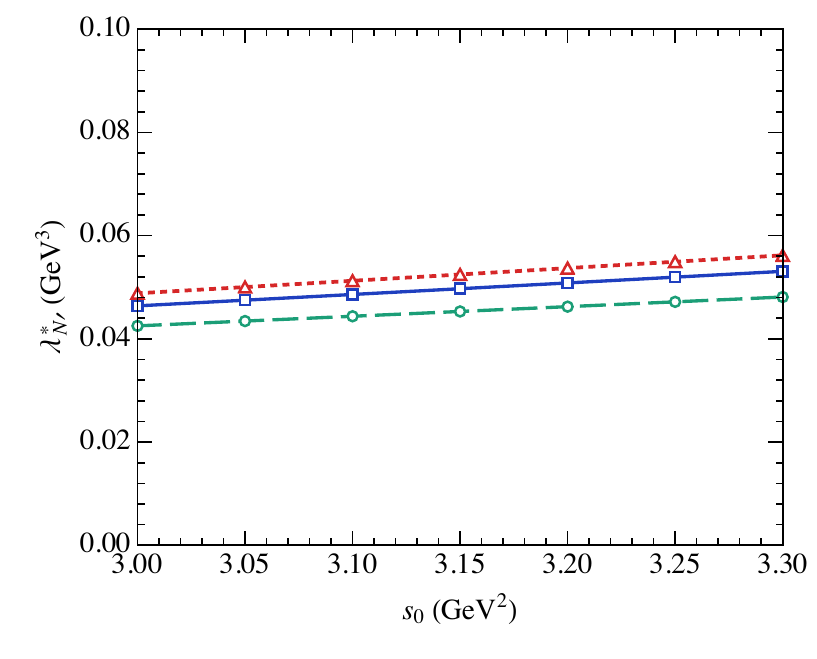}\\[1.0ex]
	\includegraphics[width=0.48\textwidth]{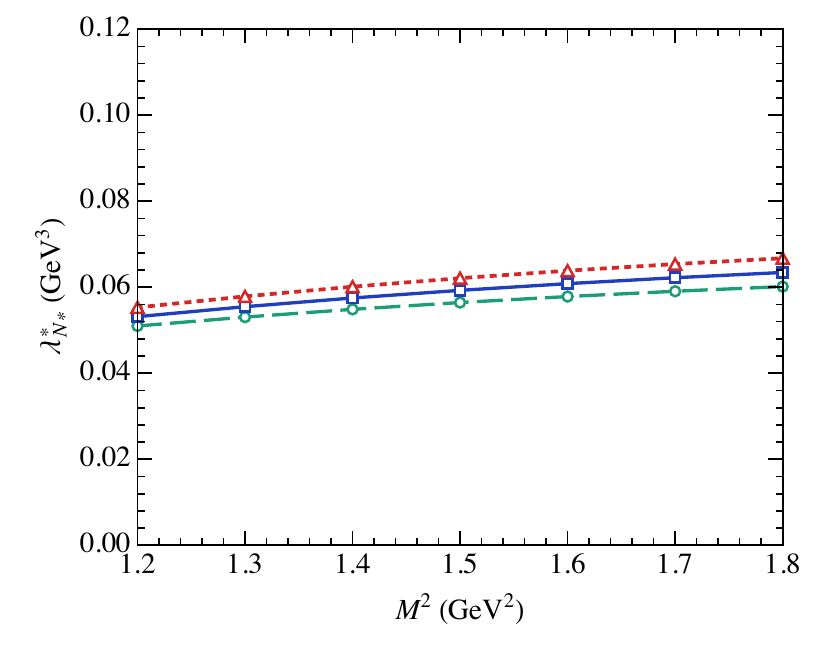}\hfill
	\includegraphics[width=0.48\textwidth]{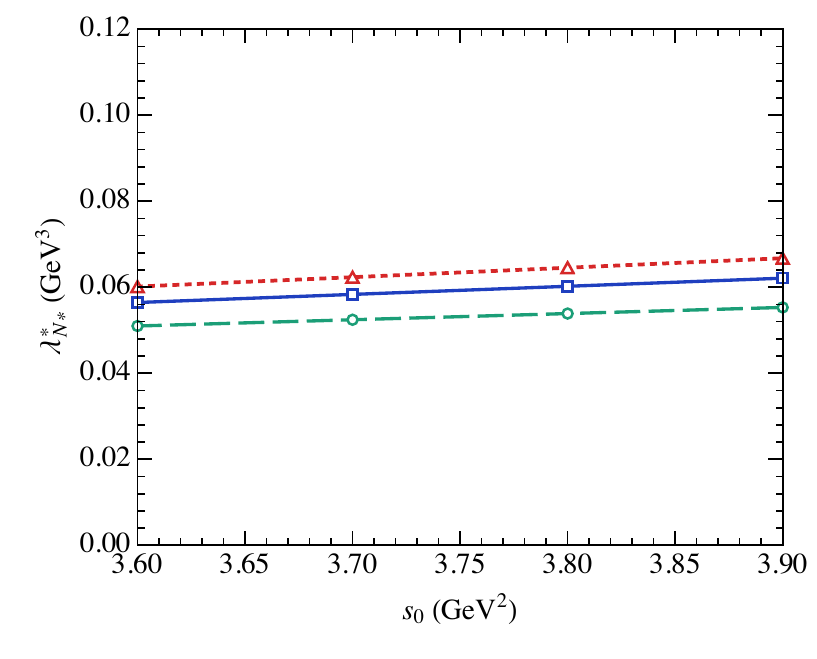}
	\caption{In-medium residues $\lambda^{*}$ at $\rho_N=\rho_N^{\mathrm{sat}}$ and $\cos\theta=-0.71$ for the $N$ (top), $N'$ (middle) and $N^*$ (bottom) states. Left column: dependence on the Borel parameter $M^2$ for three values of $s_0$ (in $\mathrm{GeV}^2$, see the legends). Right column: dependence on $s_0$ for $M^2=1.20$ (dashed), $1.50$ (solid) and $1.80~\mathrm{GeV}^2$ (dotted); in the upper panel the three curves practically coincide.}
	\label{fig:residues}
\end{figure*}

Having fixed the working windows, we examine the dependence of the in-medium masses and residues on $M^2$ and $s_0^{(k)}$ at the Ioffe point and at $\rho_N=\rho_N^{\mathrm{sat}}$; the results are shown in Figs.~\ref{fig:masses} and \ref{fig:residues}.

The in-medium masses depend only weakly on $s_0^{(k)}$ (Fig.~\ref{fig:masses}, right column), but increase monotonically with $M^2$ across the working window, by roughly $10$--$20\%$ for the three states (Fig.~\ref{fig:masses}, left column); no plateau is reached. Since $\Sigma_\nu\propto1/M^2$, Eq.~\eqref{SigmaNu}, part of this $M^2$ dependence originates from the input $\Sigma_\nu$ entering Eq.~\eqref{mu}. The residue of the $N$ state is practically independent of $M^2$ but increases with $s_0^{(1)}$, by about $35\%$ across the window, whereas the residues of the $N'$ and $N^*$ states grow with both $M^2$ and $s_0^{(k)}$, by roughly $10$--$20\%$ across the respective windows (Fig.~\ref{fig:residues}). These variations are included in the uncertainties of Table~\ref{tab:results}, together with those from the input parameters. The relative uncertainties of the masses are about $4$--$6\%$ in vacuum and $10$--$16\%$ in nuclear matter, and those of the residues about $13$--$18\%$. Because the results for the $N'$ and $N^*$ states do not show a plateau, they should be understood as carrying these uncertainties rather than as stability values.

The results at the Ioffe point are collected in Table~\ref{tab:results}.

\begin{table*}[t]
\centering
\caption{Working windows of the auxiliary parameters and the results for the
masses and residues of the $N$, $N'$ and $N^*$ states in vacuum and in
nuclear matter at $\rho_N=\rho_N^{\mathrm{sat}}$, at $\cos\theta=-0.71$.
The uncertainties originate from the variations of $M^2$ and $s_0$ and from
the input parameters. The Borel window is $M^2=1.20$-$1.80~\mathrm{GeV^2}$
for all states. The state $N'$ is identified with the Roper resonance $N(1440)$ and $N^*$ with $N(1535)$. The residues refer to the current of Eq.~\eqref{InterpolatingCurrents} with $\beta=-1$. Asymmetric uncertainties are quoted only for $m^*$, where the asymmetry is significant; in the other columns the larger of the two one-sided uncertainties is given as a symmetric one.}
\label{tab:results}
\setlength{\tabcolsep}{8pt}
\renewcommand{\arraystretch}{1.2}
\begin{tabular}{l c c c c c}
\toprule
 & & \multicolumn{2}{c}{Vacuum} & \multicolumn{2}{c}{Nuclear matter} \\
\cmidrule(lr){3-4}\cmidrule(lr){5-6}
State & $s_0~(\mathrm{GeV}^2)$ & $m~(\mathrm{GeV})$ & $\lambda~(\mathrm{GeV^3})$
 & $m^*~(\mathrm{GeV})$ & $\lambda^{*}~(\mathrm{GeV^3})$ \\
\midrule
$N\,(\tfrac12^+,\,1S)$   & $1.40$--$1.70$ & $1.006\pm0.060$ & $0.032\pm0.005$ & $0.786^{+0.125}_{-0.124}$ & $0.028\pm0.005$ \\
$N'\,(\tfrac12^+,\,2S)$  & $3.00$--$3.30$ & $1.411\pm0.058$ & $0.051\pm0.007$ & $1.154^{+0.116}_{-0.131}$ & $0.049\pm0.007$ \\
$N^*\,(\tfrac12^-,\,1P)$ & $3.60$--$3.90$ & $1.515\pm0.063$ & $0.060\pm0.008$ & $1.258^{+0.121}_{-0.138}$ & $0.058\pm0.008$ \\
\bottomrule
\end{tabular}
\end{table*}

The vacuum masses of the Roper resonance, $m_{N'}=1.411\pm0.058~\mathrm{GeV}$, and of $N(1535)$, $m_{N^*}=1.515\pm0.063~\mathrm{GeV}$, are consistent within the uncertainties with the Breit--Wigner masses $1.44$ and $1.535~\mathrm{GeV}$~\cite{ParticleDataGroup:2022pth}, whereas the nucleon mass, $m_N=1.006\pm0.060~\mathrm{GeV}$, is overestimated by about $7\%$ with respect to $0.939~\mathrm{GeV}$, slightly beyond the quoted uncertainty. In nuclear matter, the masses of the Roper resonance and $N(1535)$ are both shifted by about $-0.26~\mathrm{GeV}$ in the central values, slightly more in magnitude than that of the nucleon, $-0.22~\mathrm{GeV}$. In relative terms, however, the shifts of the Roper resonance and $N(1535)$, about $-18\%$ and $-17\%$, are smaller than that of the nucleon, about $-22\%$, but this difference is well within the uncertainties of the individual masses. The residues change by about $-13\%$, $-4\%$ and $-3\%$ for $N$, $N'$ and $N^*$, respectively; these changes are small compared with the uncertainties of the absolute values $\lambda$ and $\lambda^*$ given in Table~\ref{tab:results}. All relative changes quoted here and below refer to the central values.

Finally, we consider the density dependence of the masses and residues. For each state, the ratios $m^*/m$ and $\lambda^*/\lambda$ are evaluated at a set of densities at the Ioffe point, with $M^2$ and $s_0^{(k)}$ fixed at the central values of their working windows. The sum-rule results are available up to $\rho_N/\rho_N^{\mathrm{sat}}=1.54$ for the nucleon mass and for all residues, and up to $1.87$ and $1.65$ for the masses of $N'$ and $N^*$, respectively. With $\xi\equiv\rho_N/\rho_N^{\mathrm{sat}}$, these results are fitted by an exponential for the masses,
\begin{align}
	m_N^*(\rho_N)&=m_N\exp\big[-(0.237\pm0.007)\,\xi\big],\label{fitmN}\\
	m_{N'}^*(\rho_N)&=m_{N'}\exp\big[-(0.195\pm0.008)\,\xi\big],\label{fitmNp}\\
	m_{N^*}^*(\rho_N)&=m_{N^*}\exp\big[-(0.179\pm0.007)\,\xi\big],\label{fitmNs}
\end{align}
and by a linear function for the residues,
\begin{align}
	\lambda_N^{*}(\rho_N)&=\lambda_N\big[1-(0.113\pm0.004)\,\xi\big],\label{fitlN}\\
	\lambda_{N'}^{*}(\rho_N)&=\lambda_{N'}\big[1-(0.026\pm0.0004)\,\xi\big],\label{fitlNp}\\
	\lambda_{N^*}^{*}(\rho_N)&=\lambda_{N^*}\big[1-(0.038\pm0.0007)\,\xi\big],\label{fitlNs}
\end{align}
where the vacuum values $m_h$ and $\lambda_h$ are those of Table~\ref{tab:results}. Both forms are normalized to unity at $\xi=0$ and contain a single free parameter. They are phenomenological parametrizations and are not derived from the sum rules. The central values of the parameters are obtained by a least-squares fit to the sum-rule points.

\begin{figure*}[!tp]
	\centering
	\includegraphics[width=0.48\textwidth]{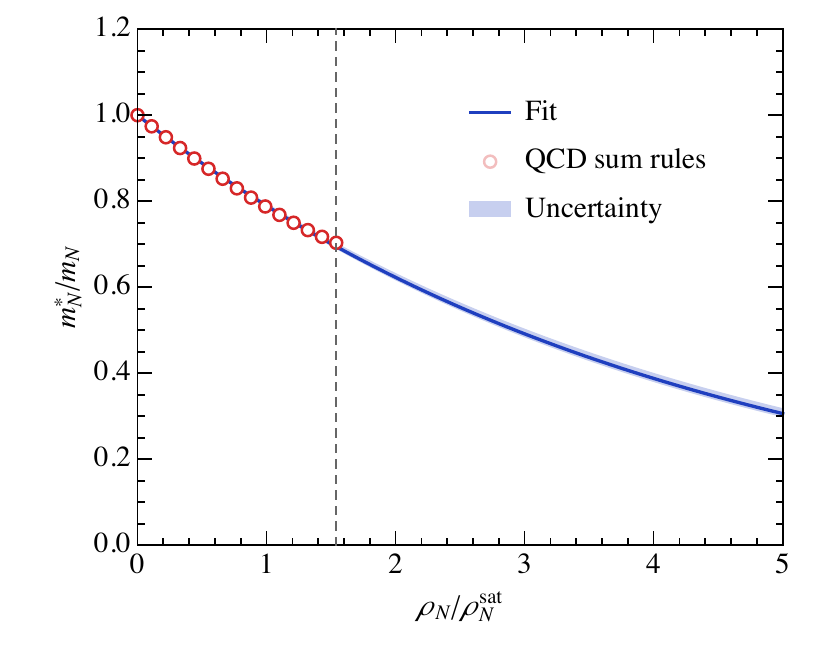}\hfill
	\includegraphics[width=0.48\textwidth]{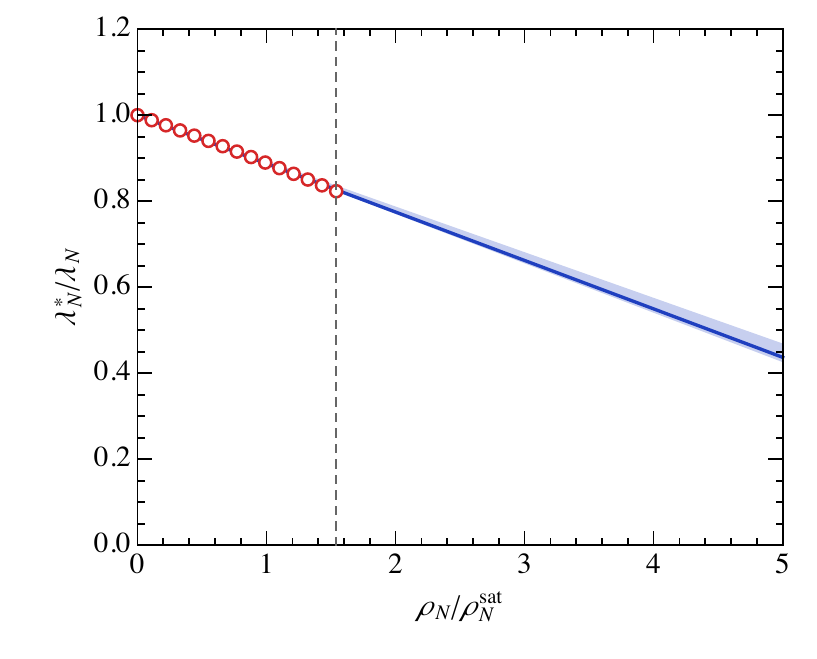}\\[1.0ex]
	\includegraphics[width=0.48\textwidth]{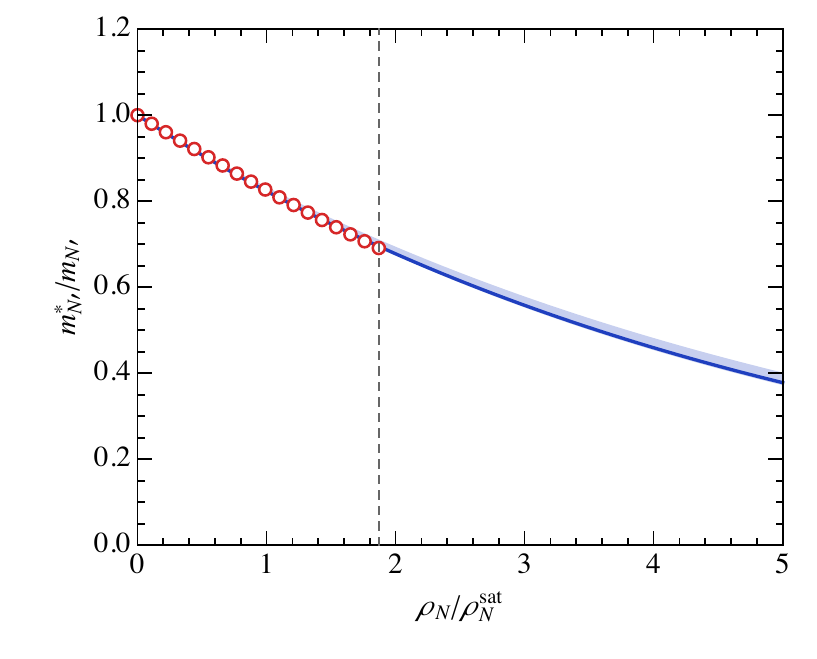}\hfill
	\includegraphics[width=0.48\textwidth]{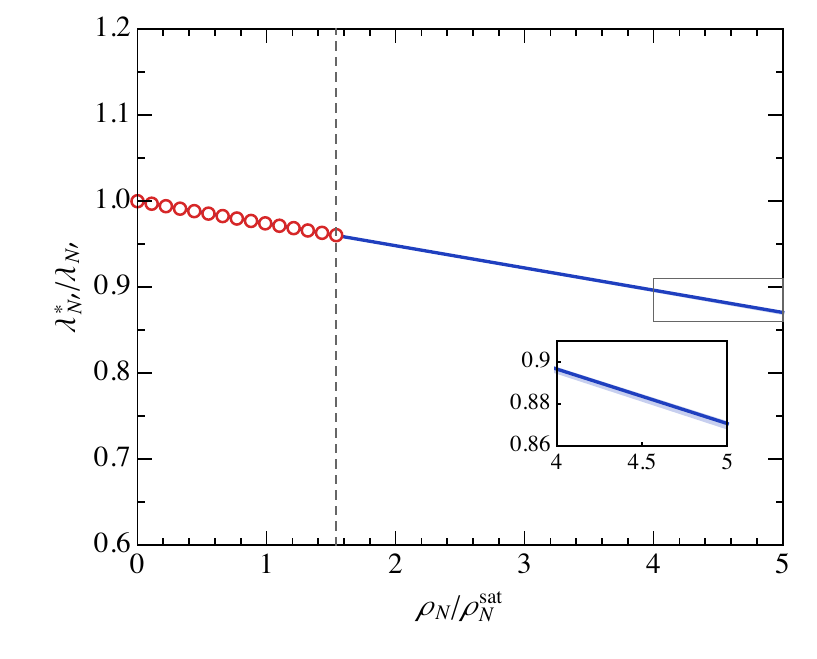}\\[1.0ex]
	\includegraphics[width=0.48\textwidth]{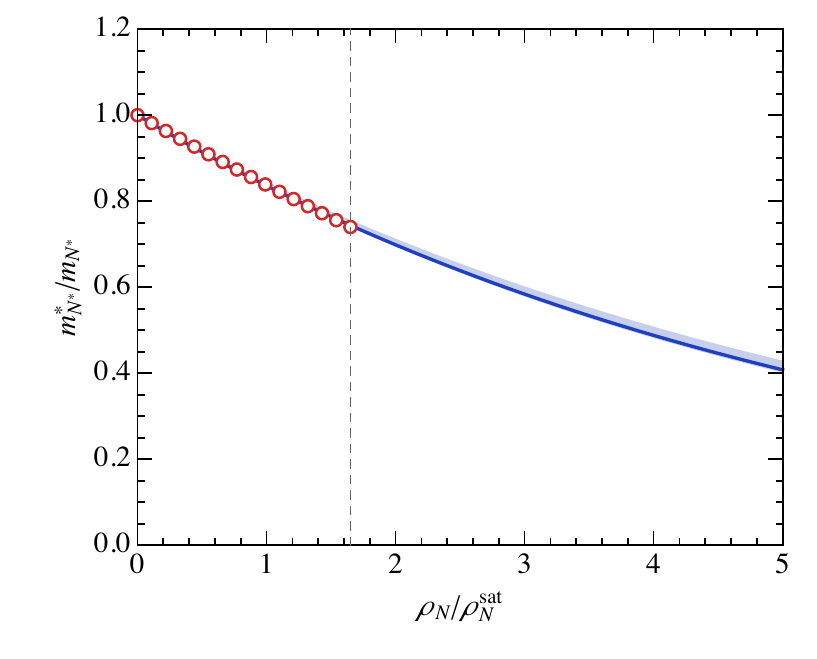}\hfill
	\includegraphics[width=0.48\textwidth]{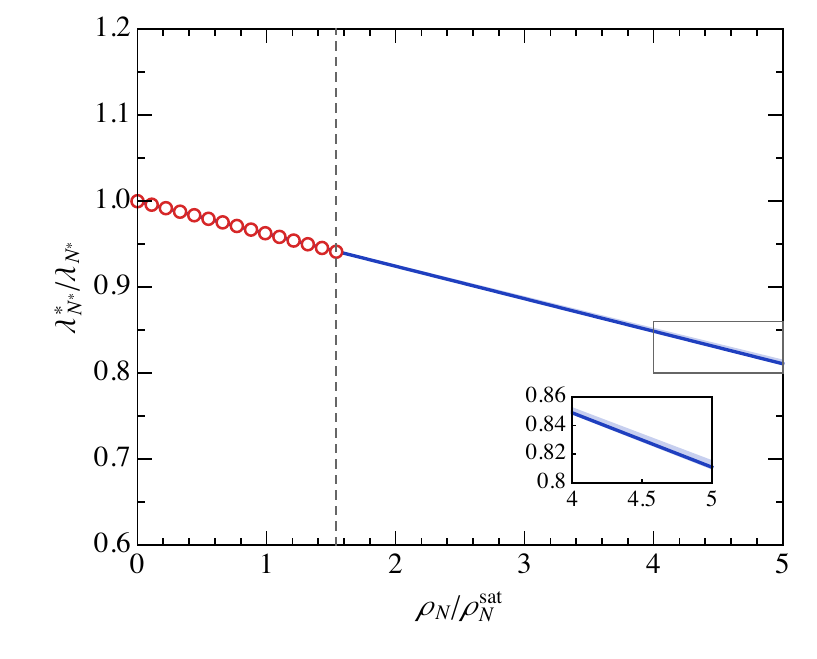}
	\caption{Ratios $m^*/m$ (left column) and $\lambda^{*}/\lambda$ (right column) of the $N$ (top), $N'$ (middle) and $N^*$ (bottom) states as functions of $\rho_N/\rho_N^{\mathrm{sat}}$ at the Ioffe point, $\cos\theta=-0.71$, and at fixed values of the auxiliary parameters (see text). The circles show the sum-rule results, the solid lines the fits of Eqs.~\eqref{fitmN}--\eqref{fitlNs} and the shaded bands the uncertainties of the fits, defined by the spread of the local slopes (see text); the bands do not include the uncertainties of the sum-rule results themselves. The vertical dashed lines mark the upper end of the density range of the sum-rule results; beyond it the curves are extrapolations. The insets in the panels of $\lambda_{N'}^{*}/\lambda_{N'}$ and $\lambda_{N^*}^{*}/\lambda_{N^*}$ magnify the bands for $4\leq\rho_N/\rho_N^{\mathrm{sat}}\leq5$; note that the vertical axes of these two panels start at 0.6.}
	\label{fig:density}
\end{figure*}

The uncertainties in Eqs.~\eqref{fitmN}--\eqref{fitlNs} and the shaded bands in Fig.~\ref{fig:density} are obtained in the same way. For each sum-rule point $\xi_i>0$ we determine the value of the parameter for which the parametrization passes exactly through that point, $b_i=-\ln[m^*_i/m]/\xi_i$ for the masses and $a_i=[1-\lambda^*_i/\lambda]/\xi_i$ for the residues. These local slopes would all be equal if the sum-rule results followed the chosen functional form exactly, so that their spread measures the deviation of the results from it. With $b_{\min}$ and $b_{\max}$ denoting the smallest and the largest of the $b_i$ (and likewise $a_{\min}$ and $a_{\max}$), the quoted uncertainty is half of the range, $(b_{\max}-b_{\min})/2$ [$(a_{\max}-a_{\min})/2$], and the band is the region between the curves $\exp(-b_{\max}\xi)$ and $\exp(-b_{\min}\xi)$ [$1-a_{\max}\xi$ and $1-a_{\min}\xi$]. By construction, the band contains all sum-rule points; it differs slightly from the band $\text{(central value)}\pm\text{(quoted uncertainty)}$ because the least-squares value does not coincide with the midpoint of the range. We stress that these bands quantify only how well the simple functional forms describe the sum-rule points in the available density range. They do not include the uncertainties of the sum-rule results themselves, which at $\rho_N=\rho_N^{\mathrm{sat}}$ are $10$--$16\%$ for $m^*$ and $13$--$18\%$ for $\lambda^*$ (Table~\ref{tab:results}), nor the dependence of the ratios on $M^2$, $s_0^{(k)}$ and the other inputs, which has not been studied separately, nor the model dependence of the extrapolation to densities beyond the available range. The bands are therefore not confidence intervals; for the residues of $N'$ and $N^*$ they are barely visible on the scale of Fig.~\ref{fig:density}, which is why they are magnified in the insets.

The fitted masses reproduce the ratios $m^*/m$ of Table~\ref{tab:results} at $\rho_N=\rho_N^{\mathrm{sat}}$ to within about $1\%$; the fits refer to the central values of $M^2$ and $s_0^{(k)}$, whereas the entries of Table~\ref{tab:results} are the central values over the working windows, which accounts for this small difference. The exponents indicate a somewhat weaker density dependence of the masses of the excited states than that of the nucleon, and the residue of the $N$ state decreases about four and three times faster with density than those of the $N'$ and $N^*$ states, respectively. The fits describe the sum-rule results only in the density range where these are available, i.e.\ to the left of the vertical dashed lines in Fig.~\ref{fig:density}. Beyond this range the curves are extrapolations that merely illustrate the functional form and should not be interpreted as predictions; for example, allowing for a quadratic term in the exponent changes the extrapolated ratio $m_N^*/m_N$ at $\rho_N=5\rho_N^{\mathrm{sat}}$ from $0.31$ to $0.39$.

We conclude this section by listing the limitations of the present analysis. (i) The vector self-energy is an input, Eq.~\eqref{SigmaNu}, used for all three states, and the in-medium mass shifts depend directly on it; the sensitivity of the results to this input is not quantified here. (ii) The quasiparticle energies $p_0^{(h)}$ are fixed at the physical masses. (iii) The $\slashed{p}$ structure does not distinguish the two parities, so that the $N'$ and $N^*$ results are effective pole parameters that may also contain contributions of nearby states with the same quantum numbers. (iv) The results are given at the Ioffe point, and the uncertainty associated with the mixing parameter is not included. (v) The changes of the mass splittings at $\rho_N=\rho_N^{\mathrm{sat}}$, from about $0.51$ to $0.47~\mathrm{GeV}$ for $N^*$ and $N$ and from about $0.40$ to $0.37~\mathrm{GeV}$ for $N'$ and $N$, are smaller than the uncertainties of the individual masses, so that no firm conclusion on the restoration of chiral symmetry can be drawn from them. (vi) The reductions of the nucleon mass and residue reported in Ref.~\cite{Azizi:2014} differ from the present central values, $-22\%$ for the mass and $-13\%$ for the residue; a direct comparison requires identical inputs, working windows and definitions of the residue, which we have not attempted here. (vii) In the upper part of the Borel window, $M^2\gtrsim1.4~\mathrm{GeV}^2$, the FTRC is below $50\%$ (Fig.~\ref{fig:FTRC}). (viii) The density-dependent ratios are evaluated at fixed central values of $M^2$ and $s_0^{(k)}$, and the bands in Fig.~\ref{fig:density} reflect only the quality of the fits, not the uncertainties of the sum rules; the extrapolation beyond the available density range is model dependent.


\section{Summary and conclusion}\label{Sum}

We have investigated the masses and residues of the nucleon $N(939)$, the Roper resonance $N(1440)$ and the negative-parity resonance $N(1535)$ in vacuum and in cold, isospin-symmetric nuclear matter using QCD sum rules with the general interpolating current. The three states were extracted successively from the $\slashed{p}$ structure of the correlation function, using state-dependent continuum thresholds and the previously obtained lower-lying states as input at each stage. The vector self-energy was adopted from Ref.~\cite{Cohen:1995review}, and the analysis was performed at the Ioffe point of the mixing parameter.

In vacuum, the masses of $N(1440)$ and $N(1535)$ are consistent with the experimental values within the uncertainties, while the nucleon mass is overestimated by about $7\%$. At nuclear saturation density, the central values of the masses decrease by about $22\%$, $18\%$ and $17\%$, and those of the residues by about $13\%$, $4\%$ and $3\%$, for $N$, $N(1440)$ and $N(1535)$, respectively. The density dependence of the results is parametrized by exponential functions for the masses and linear functions for the residues, Eqs.~\eqref{fitmN}--\eqref{fitlNs}. Within the present approach, the masses of the excited states thus decrease somewhat less than that of the nucleon, although this difference is smaller than the uncertainties, whereas the changes of their residues are small compared with the uncertainties.

The mass splittings between $N(1535)$ and $N$, and between $N(1440)$ and $N$, decrease from about $0.51$ to $0.47~\mathrm{GeV}$ and from about $0.40$ to $0.37~\mathrm{GeV}$, respectively, while that between $N(1535)$ and $N(1440)$ remains at about $0.10~\mathrm{GeV}$. These changes are smaller than the uncertainties of the individual masses, so the results are compatible with, but do not establish, a partial restoration of chiral symmetry in nuclear matter. We note that the in-medium shifts depend directly on the adopted vector self-energy, and that the $N(1440)$ and $N(1535)$ results are effective pole parameters, since the $\slashed{p}$ structure does not distinguish the two parities.

\appendix

\section{OPE side of the $\slashed{p}$ structure}\label{app:ope}

In this appendix we give the Borel-transformed OPE amplitude of the $\slashed{p}$ structure, $\hat{B}\Pi^{\mathrm{OPE}}_{\slashed{p}}(M^2,s_0,\beta)$, which enters the sum rules of Eqs.~\eqref{stage1}--\eqref{stage3}; $s_0$ stands for $s_0^{(k)}$. We use the abbreviations
\begin{align}
	\mathcal{A}(\beta)&=5+\beta(2+5\beta),\nonumber\\
	\mathcal{M}(\beta)&=3(1+\beta)m_d+(2+4\beta)m_u,\nonumber
\end{align}
with $m_q=(m_u+m_d)/2$. The condensates are those of Table~\ref{tab:Parameter}, evaluated at the density $\rho_N$, and $\langle g_s^2G^2\rangle=4\pi^2\langle\frac{\alpha_s}{\pi}G^2\rangle$. The result reads
\begin{align}
	&\hat{B}\Pi^{\mathrm{OPE}}_{\slashed{p}}(M^2,s_0,\beta) =-\frac{\mathcal{A}}{256\pi^4}\int_0^{s_0}\!ds\,e^{-s/M^2}s^2\nonumber\\
	&-\frac{6+\beta+5\beta^2}{1024\pi^4}\,
	\langle g_s^2G^2\rangle_{\rho_N} \int_0^{s_0}\!ds\,e^{-s/M^2}\nonumber\\
	&+\frac{1}{72\pi^2}\int_0^{s_0}\!ds\,e^{-s/M^2}\Big[\big(9(\beta-1)\mathcal{M}-8\mathcal{A}m_q\big)
	\langle\bar{q}q\rangle_{\rho_N}\nonumber\\
	&+3\mathcal{A}\,p_0\langle q^{\dagger}q\rangle_{\rho_N}+5\mathcal{A}\,\langle q^{\dagger}iD_0q\rangle_{\rho_N}\Big]+\frac{\beta-1}{192\pi^2M^2}\Big[8\mathcal{M}p_0^2\nonumber\\
	&-\big(40(1+\beta)m_d+(26+43\beta)m_u\big)M^2\Big]\langle\bar{q}g_s\sigma Gq\rangle_{\rho_N}\nonumber\\
	&+\frac{1}{576\pi^2M^2}\Big[8\mathcal{A}p_0^3-3\big(1+6\beta+3\beta^2\big)M^2p_0\Big]\langle\bar{q}g_s\sigma Gq\rangle_{\rho_N}\nonumber\\
	&-\frac{\beta-1}{48\pi^2M^2}\Big[(1+5\beta)m_uM^2-32(1+2\beta)m_up_0^2\nonumber\\
	&-4(1+\beta)m_d\big(M^2+12p_0^2\big)\Big]\langle\bar{q}iD_0iD_0q\rangle_{\rho_N}\nonumber\\
	&-\frac{\mathcal{A}}{12\pi^2M^2}\big(M^2p_0-2p_0^3\big)\langle q^{\dagger}iD_0iD_0q\rangle_{\rho_N}\nonumber\\
	&-\frac{1}{144\pi^2}\Big[16\mathcal{A}p_0^2+3(\beta-1)m_q\big(4(1+\beta)m_d\nonumber\\
	&-(1+5\beta)m_u\big)\Big]\langle q^{\dagger}iD_0q\rangle_{\rho_N}\nonumber\\
	&+\frac{\mathcal{A}}{36\pi^2}\,m_q\,p_0^2\,
	\langle\bar{q}q\rangle_{\rho_N}-\frac{\beta-1}{4\pi^2}\,m_q\,\mathcal{M}\,p_0\,
	\langle q^{\dagger}q\rangle_{\rho_N}.
\end{align}

\begin{acknowledgments}
This work is based upon research funded by the Iran National Science Foundation (INSF) under project No.~40408515.
\end{acknowledgments}

\section*{Declaration of AI-assisted language editing}
The authors have used AI tools, only for language editing and improving the readability of the manuscript. The authors have reviewed and edited the manuscript and take full responsibility for its scientific content.




\begin{thebibliography}{99}

\bibitem{Hayano:2010}
R.~S.~Hayano and T.~Hatsuda,
``Hadron properties in the nuclear medium,''
\href{https://doi.org/10.1103/RevModPhys.82.2949}{Rev. Mod. Phys. \textbf{82}, 2949 (2010)}.


\bibitem{Kornakov:2018xxx}
G.~Kornakov [HADES],
``Measurements and understanding of fundamental properties of hot and dense nuclear matter with HADES,''
\href{https://doi.org/10.1088/1742-6596/1024/1/012006}{J. Phys. Conf. Ser. \textbf{1024}, no.1, 012006 (2018)}.

\bibitem{HADES:2019mac}
J.~Adamczewski-Musch \textit{et al.} [HADES],
``Strong absorption of hadrons with hidden and open strangeness in nuclear matter,''
\href{https://doi.org/10.1103/PhysRevLett.123.022002}{Phys. Rev. Lett. \textbf{123}, no.2, 022002 (2019)}.

\bibitem{NA61SHINE:2020iqu}
A.~Acharya \textit{et al.} [NA61/SHINE],
``Measurements of $\pi^\pm$, $K^\pm$, $p$ and $\bar{p}$ spectra in $^7\text{Be}+^9\text{Be}$ collisions at beam momenta from $19A$ to $150A\text{ GeV}/c$ with the NA61/SHINE spectrometer at the CERN SPS,''
\href{https://doi.org/10.1140/epjc/s10052-020-08733-x}{Eur. Phys. J. C \textbf{81}, no.1, 73 (2021)}.

\bibitem{CBM:2016kpk}
T.~Ablyazimov \textit{et al.} [CBM],
``Challenges in QCD matter physics -The scientific programme of the Compressed Baryonic Matter experiment at FAIR,''
\href{https://doi.org/10.1140/epja/i2017-12248-y}{Eur. Phys. J. A \textbf{53}, no.3, 60 (2017)}.

\bibitem{MPD:2022qhn}
V.~Abgaryan \textit{et al.} [MPD],
``Status and initial physics performance studies of the MPD experiment at NICA,''
\href{https://doi.org/10.1140/epja/s10050-022-00750-6}{Eur. Phys. J. A \textbf{58}, no.7, 140 (2022)}.


\bibitem{Shifman:1978bx}
M.~A.~Shifman, A.~I.~Vainshtein and V.~I.~Zakharov,
``QCD and Resonance Physics. Theoretical Foundations,''
\href{https://doi.org/10.1016/0550-3213(79)90022-1}{Nucl. Phys. B \textbf{147}, 385 (1979)}.

\bibitem{Shifman:1978by}
M.~A.~Shifman, A.~I.~Vainshtein and V.~I.~Zakharov,
``QCD and Resonance Physics. Applications,''
\href{https://doi.org/10.1016/0550-3213(79)90023-3}{Nucl. Phys. B \textbf{147}, 448 (1979)}.

\bibitem{Ioffe:1981kw}
B.~L.~Ioffe,
``Calculation of Baryon Masses in Quantum Chromodynamics,''
\href{https://doi.org/10.1016/0550-3213(81)90259-5}{Nucl. Phys. B \textbf{188}, 317 (1981)},
[erratum: \href{https://doi.org/10.1016/0550-3213(81)90315-1}{Nucl. Phys. B \textbf{191}, 591 (1981)}].

\bibitem{Ioffe:1983ju}
B.~L.~Ioffe,
``On the Choice of Quark Currents in the QCD Sum Rules for Baryon Masses,''
\href{https://doi.org/10.1007/BF01571709}{Z. Phys. C \textbf{18}, 67 (1983)}.

\bibitem{Zhang:2025baryons}
S.-Q.~Zhang and C.-F.~Qiao,
``Baryons and baryoniums in the perspective of QCD sum rules,''
\href{https://doi.org/10.1007/s43673-026-00192-y}{AAPPS Bull. \textbf{36}, no.1, 12 (2026)}.

\bibitem{Shifman:1998snapshots}
M.~Shifman,
``Snapshots of hadrons or the story of how the vacuum medium determines the properties of the classical mesons which are produced, live and die in the QCD vacuum,''
\href{https://doi.org/10.1143/PTPS.131.1}{Prog. Theor. Phys. Suppl. \textbf{131}, 1 (1998)}.

\bibitem{Leinweber:1994nm}
D.~B.~Leinweber,
``Nucleon properties from unconventional interpolating fields,''
\href{https://doi.org/10.1103/PhysRevD.51.6383}{Phys. Rev. D \textbf{51}, 6383 (1995)}.

\bibitem{Ohtani:2012parity}
K.~Ohtani, P.~Gubler and M.~Oka,
``Parity projection of QCD sum rules for the nucleon,''
\href{https://doi.org/10.1103/PhysRevD.87.034027}{Phys. Rev. D \textbf{87}, 034027 (2013)}.

\bibitem{Nasrallah:2013}
N.~F.~Nasrallah and K.~Schilcher,
``New sum rule determination of the nucleon mass and strangeness content,''
\href{https://doi.org/10.1103/PhysRevC.89.045202}{Phys. Rev. C \textbf{89}, 045202 (2014)}.

\bibitem{Nasrallah:2023}
N.~F.~Nasrallah and K.~Schilcher,
``Nucleon resonance masses from QCD sum rules,''
\href{https://arxiv.org/abs/2308.04560}{arXiv:2308.04560 [hep-ph]} (2023).

\bibitem{Smilga:2026}
A.~Smilga,
``QCD sum rules: Borel parameter vs Euclidean time,''
\href{https://doi.org/10.1103/246r-cx17}{Phys. Rev. D \textbf{114}, 074018 (2026)}.

\bibitem{Cohen:1995review}
T.~D.~Cohen, R.~J.~Furnstahl, D.~K.~Griegel and X.~Jin,
``QCD sum rules and applications to nuclear physics,''
\href{https://doi.org/10.1016/0146-6410(95)00043-I}{Prog. Part. Nucl. Phys. \textbf{35}, 221 (1995)}.

\bibitem{Furnstahl:1996new}
R.~J.~Furnstahl, X.~Jin and D.~B.~Leinweber,
``New QCD sum rules for nucleons in nuclear matter,''
\href{https://doi.org/10.1016/0370-2693(96)01043-X}{Phys. Lett. B \textbf{387}, 253 (1996)}.

\bibitem{Drukarev:2001}
E.~G.~Drukarev, M.~G.~Ryskin and V.~A.~Sadovnikova,
``QCD condensates and hadron parameters in nuclear matter: self-consistent treatment, sum rules and all that,''
\href{https://doi.org/10.1016/S0146-6410(01)00153-3}{Prog. Part. Nucl. Phys. \textbf{47}, 73 (2001)} .

\bibitem{Drukarev:2004}
E.~G.~Drukarev, M.~G.~Ryskin and V.~A.~Sadovnikova,
``QCD sum rules description of nucleons in asymmetric nuclear matter,''
\href{https://doi.org/10.1103/PhysRevC.70.065206}{Phys. Rev. C \textbf{70}, 065206 (2004)}

\bibitem{Drukarev:2009}
E.~G.~Drukarev, M.~G.~Ryskin and V.~A.~Sadovnikova,
``Nucleon QCD sum rules in nuclear matter including radiative corrections,''
\href{https://doi.org/10.1103/PhysRevC.80.045208}{Phys. Rev. C \textbf{80}, 045208 (2009)}

\bibitem{Drukarev:2018}
E.~G.~Drukarev, M.~G.~Ryskin and V.~A.~Sadovnikova,
``Equilibrium of nuclear matter in QCD sum rules,''
\href{https://doi.org/10.1140/epja/i2019-12713-7}{Eur. Phys. J. A \textbf{55}, no.3, 34 (2019)}.

\bibitem{Sadovnikova:2005}
V.~A.~Sadovnikova, E.~G.~Drukarev and M.~G.~Ryskin,
``Nucleon QCD sum rules with radiative corrections,''
\href{https://doi.org/10.1103/PhysRevD.72.114015}{Phys. Rev. D \textbf{72}, 114015 (2005)}.

\bibitem{Mallik:2009}
S.~Mallik and S.~Sarkar,
``QCD sum rule for nucleon in nuclear matter,''
\href{https://doi.org/10.1140/epjc/s10052-009-1182-0}{Eur. Phys. J. C \textbf{65}, 247 (2010)}.


\bibitem{Azizi:2014}
K.~Azizi and N.~Er,
``Properties of nucleon in nuclear matter: once more,''
\href{https://doi.org/10.1140/epjc/s10052-014-2904-5}{Eur. Phys. J. C \textbf{74}, 2904 (2014)}.

\bibitem{Azizi:2015thermal}
K.~Azizi and G.~Kaya,
``Modifications on nucleon parameters at finite temperature,''
\href{https://doi.org/10.1140/epjp/i2015-15172-7}{Eur. Phys. J. Plus \textbf{130}, 172 (2015)}.

\bibitem{Leutwyler:1990}
H.~Leutwyler and A.~V.~Smilga,
``Nucleons at finite temperature,''
\href{https://doi.org/10.1016/0550-3213(90)90332-8}{Nucl. Phys. B \textbf{342}, 302 (1990)}.

\bibitem{Adami:1992}
C.~Adami and I.~Zahed,
``Finite-temperature QCD sum rules for the nucleon,''
\href{https://doi.org/10.1103/PhysRevD.45.4312}{Phys. Rev. D \textbf{45}, 4312 (1992)}.

\bibitem{Mallik:2001}
S.~Mallik and S.~Sarkar,
``Spectral representation and QCD sum rules for nucleon at finite temperature,''
\href{https://doi.org/10.1103/PhysRevD.65.016002}{Phys. Rev. D \textbf{65}, 016002 (2002)}.

\bibitem{Azizi:2026kaons}
K.~Azizi, G.~Bozk{\i}r, N.~Er and A.~T{\"u}rkan,
``Kaons in hot and dense QCD,''
\href{https://doi.org/10.1103/7lkm-qjm9}{Phys. Rev. D \textbf{113}, 094024 (2026)}.

\bibitem{Burkert:2019}
V.~D.~Burkert and C.~D.~Roberts,
``Colloquium: Roper resonance: Toward a solution to the fifty year puzzle,''
\href{https://doi.org/10.1103/RevModPhys.91.011003}{Rev. Mod. Phys. \textbf{91}, 011003 (2019)}.

\bibitem{Burkert:2025}
V.~Burkert and E.~Klempt,
``The Roper resonance and kin,''
\href{https://doi.org/10.5506/APhysPolB.57.2-A4}{Acta Phys. Pol. B \textbf{57}, 2-A4 (2026)}.

\bibitem{Roberts:2013}
D.~S.~Roberts, W.~Kamleh and D.~B.~Leinweber,
``Wave function of the Roper from lattice QCD,''
\href{https://doi.org/10.1016/j.physletb.2013.06.056}{Phys. Lett. B \textbf{725}, 164 (2013)}.

\bibitem{Mahbub:2012}
M.~S.~Mahbub \textit{et al.} [CSSM Lattice],
``Roper Resonance in 2+1 Flavor QCD,''
\href{https://doi.org/10.1016/j.physletb.2011.12.048}{Phys. Lett. B \textbf{707}, 389 (2012)}.


\bibitem{Liu:2016}
Z.-W.~Liu, W.~Kamleh, D.~B.~Leinweber, F.~M.~Stokes, A.~W.~Thomas and J.-J.~Wu,
``Hamiltonian effective field theory study of the $\mathbf{N^*(1440)}$ resonance in lattice QCD,''
\href{https://doi.org/10.1103/PhysRevD.95.034034}{Phys. Rev. D  \textbf{95}, 034034 (2017)}.


\bibitem{Owa:2025}
S.~Owa, D.~B.~Leinweber and A.~W.~Thomas,
``Nucleon resonance structure up to 2 GeV and the nature of the Roper resonance,''
\href{https://doi.org/10.1103/tt7s-p9gj}{Phys. Rev. D  \textbf{111}, 116002 (2025)}.

\bibitem{Matheus:2003}
R.~D.~Matheus, F.~S.~Navarra, M.~Nielsen, R.~Rodrigues da Silva and S.~H.~Lee,
``Are $\Theta^+$ and the Roper resonance diquark-diquark-antiquark states?,''
\href{https://doi.org/10.1016/j.physletb.2003.10.053}{Phys. Lett. B \textbf{578}, 323 (2004)}.

\bibitem{Jido:1996}
D.~Jido, N.~Kodama and M.~Oka,
``Negative-parity nucleon resonance in the QCD sum rule,''
\href{https://doi.org/10.1103/PhysRevD.54.4532}{Phys. Rev. D \textbf{54}, 4532 (1996)}.

\bibitem{Oka:1997}
M.~Oka, D.~Jido and A.~Hosaka,
``Negative parity baryons in the QCD sum rule,''
\href{https://doi.org/10.1016/S0375-9474(97)00643-X}{Nucl. Phys. A \textbf{629}, 156C (1998)}.

\bibitem{Jido:1998}
D.~Jido, Y.~Nemoto, M.~Oka and A.~Hosaka,
``Chiral symmetry for positive and negative parity nucleons,''
\href{https://doi.org/10.1016/S0375-9474(99)00844-1}{Nucl. Phys. A \textbf{671}, 471 (2000)}.

\bibitem{Jido:2002}
D.~Jido, H.~Nagahiro and S.~Hirenzaki,
``Medium effects to the $N(1535)$ resonance and $\eta$ mesic nuclei,''
\href{https://doi.org/10.1103/PhysRevC.66.045202}{Phys. Rev. C \textbf{66}, 045202 (2002)}.

\bibitem{Suenaga:2017}
D.~Suenaga,
``Examination of $N^*(1535)$ as a probe to observe the partial restoration of chiral symmetry in nuclear matter,''
\href{https://doi.org/10.1103/PhysRevC.97.045203}{Phys. Rev. C \textbf{97}, 045203 (2018)}.

\bibitem{Ohtani:2016}
K.~Ohtani, P.~Gubler and M.~Oka,
``Negative-parity nucleon excited state in nuclear matter,''
\href{https://doi.org/10.1103/PhysRevC.94.045203}{Phys. Rev. C \textbf{94}, 045203 (2016)}.

\bibitem{Reinders:1985}
L.~J.~Reinders, H.~Rubinstein and S.~Yazaki,
``Hadron Properties from QCD Sum Rules,''
\href{https://doi.org/10.1016/0370-1573(85)90065-1}{Phys. Rept. \textbf{127}, 1 (1985)}.

\bibitem{Jin:1992id}
X.~m.~Jin, T.~D.~Cohen, R.~J.~Furnstahl and D.~K.~Griegel,
``QCD sum rules for nucleons in nuclear matter. 2.,''
\href{https://doi.org/10.1103/PhysRevC.47.2882}{Phys. Rev. C \textbf{47}, 2882-2900 (1993)}.

\bibitem{ParticleDataGroup:2022pth}
S.~Navas \textit{et al.} [Particle Data Group],
``Review of Particle Physics,''
\href{https://doi.org/10.1103/PhysRevD.110.030001}{Phys. Rev. D \textbf{110}, 030001 (2024)}.



\end{thebibliography}
\end{document}